\documentclass[aps,showpacs,pra,reprint,superscriptaddress,preprintnumbers,amsmath,amssymb,twocolumn,longbibliography,footinbib]{revtex4-2}
\usepackage[utf8]{inputenc}
\usepackage[T1]{fontenc}
\usepackage{graphicx}% Include figure files
\usepackage{dcolumn}% Align table columns on decimal point
\usepackage{appendix}
\usepackage{amsmath}
\usepackage{bm}% bold math
\usepackage[dvipsnames]{xcolor}
\usepackage{multirow}
\usepackage{lipsum}
\newcommand{\relaxket}[1]{\lvert{#1}\rangle}

\usepackage{subfigure}
\usepackage{bbm}
\usepackage{enumerate}

\usepackage[
bookmarks=true,
colorlinks,
linkcolor=blue,
urlcolor=blue,
citecolor=black,
plainpages=false,
pdfpagelabels,
final,
breaklinks=true
]{hyperref}

\usepackage{titlesec}

\usepackage{array}

\usepackage{physics}

\begin{document}
\allowdisplaybreaks

\title{Ellipsoids in above-threshold ionization:~efficient encoding of macroscopic coherent state superpositions}

\author{J.~Rivera-Dean}
\email{physics.jriveradean@proton.me}
\email{javier.dean@ucl.ac.uk}
\affiliation{Department of Physics and Astronomy, University College London, Gower Street, London WC1E 6BT, UK}

\author{P.~Stammer}
\affiliation{ICFO -- Institut de Ciencies Fotoniques, The Barcelona Institute of Science and Technology, 08860 Castelldefels (Barcelona)}
\affiliation{Atominstitut, Technische Universität Wien, 1020 Vienna, Austria}

\author{M.~Płodzień}
\affiliation{Instytut Fizyki Teoretycznej, Wydzia\l{} Fizyki, Astronomii i Informatyki Stosowanej, Uniwersytet Jagiello\'nski, \L{}ojasiewicza 11, PL-30-348 Krak\'ow, Poland}

\author{C.~Figueira de Morisson Faria}
\affiliation{Department of Physics and Astronomy, University College London, Gower Street, London WC1E 6BT, UK}

\author{M.~Khokhlova}
\affiliation{Department of Physics, King's College London, Strand Campus, London WC2R 2LS, UK}

\author{E.~Pisanty}
\affiliation{Department of Physics, King's College London, Strand Campus, London WC2R 2LS, UK}

\author{M.~Lewenstein}
\affiliation{ICFO -- Institut de Ciencies Fotoniques, The Barcelona Institute of Science and Technology, 08860 Castelldefels (Barcelona)}

\author{F.~Centrone}
\affiliation{ICFO -- Institut de Ciencies Fotoniques, The Barcelona Institute of Science and Technology, 08860 Castelldefels (Barcelona)}

%TC:ignore
\begin{abstract}
		In above-threshold ionization (ATI), semiclassical theories predict photoelectrons with discrete energies, appearing as concentric rings in the final two-dimensional photoelectron momentum distribution.~Here we show that, when the driving field is treated quantum mechanically, these circular rings generalize to ellipsoids, with each ATI channel associated with a distinct field amplitude and ponderomotive energy. For bright squeezed drivers, multiple channels can contribute coherently to a given photoelectron momentum, so that momentum-resolved heralding projects the field onto macroscopic optical states with strong non-Gaussian features.~Since the extremely large mean photon numbers of these states rule out Fock-space numerics, we characterize the heralded states analytically using a bosonic encoding, which yields closed-form expressions for their quantum optical and quantum information properties.~We further show how the polarization of the squeezed mode and coherent displacements control their non-Gaussian features. Finally, using the quantum Fisher information, we quantify the information encoded in the joint light-matter state and show that measurements of just the photoelectron generally access only part of it. These results suggest ATI as a platform for macroscopic non-Gaussian state engineering and reveal light-matter correlations as a potential resource beyond the heralded optical state.    
\end{abstract}
%TC:endignore

\maketitle

\section{INTRODUCTION}
Strong-field quantum optics is located at the intersection of strong-field physics~\cite{corkum_attosecond_2007,krausz_attosecond_2009,villeneuve_attosecond_2018} and quantum optics~\cite{scully_quantum_1997,gerry_introductory_2004,vogel_quantum_2006}, seeking a two-way exchange between them~\cite{cruz-rodriguez_quantum_2024,stammer_colloquium_2025}.~In one direction, strong-field techniques~\cite{paul_observation_2001,hentschel_attosecond_2001,goulielmakis_direct_2004,pedatzur_attosecond_2015,park_direct_2018,liu_all-optical_2021} have been proposed to characterize non-classical light at extreme wavelengths~\cite{lemieux_photon_2025,tzur_measuring_2025,rivera-dean_attosecond_2026} and photon numbers~\cite{stammer_attosecond_2026,dubois_quantum_2026,gholam-mirzaei_sub-cycle_2026}, far beyond the few-photon regime of conventional quantum optical methods.~In the other, quantum optical tools have revealed strong-field processes as a resource for generating non-classical states of light~\cite{lewenstein_generation_2021,stammer_high_2022,stammer_quantum_2023,lamprou_nonlinear_2025,lange_electron-correlation-induced_2024,stammer_squeezing_2023,theidel_evidence_2024,theidel_observation_2025,yi_generation_2025,theidel_sub-poissonian_2026}.~This second direction has been further broadened by non-classical drivers that meet the intensity requirements of strong-field processes, such as bright squeezed sources~\cite{spasibko_multiphoton_2017,manceau_indefinite-mean_2019,rasputnyi_high_2024,kern_single-shot_2026,lyu_generation_2026}, not only challenging semiclassical expectations about the underlying strong-field dynamics~\cite{gorlach_high-harmonic_2023,even_tzur_photon-statistics_2023,rivera-dean_structured_2025,stammer_fluctuation-induced_2026,petrovic_generation_2026,liu_electron_2026,schimmoller_strong_2026}, but also providing new routes for quantum state engineering~\cite{tzur_generation_2024,tzur_measuring_2025,imai_heralded_2026,rivera-dean_erasing_2026,rivera-dean_emergence_2026}. 

Exploiting the potential of strong-field quantum optics, however, requires theory that can quantitatively predict the resources at hand.~In fact, strong-field physics and quantum optics owe much of their success to theoretical methods that allow analytical or quasi-analytical treatments~\cite{amini_symphony_2019,nayak_saddle_2019,SchleichFullBook,gardiner_quantum_2004}, yet combining them in the relevant regime is difficult:~quantum optical methods were developed for low photon numbers, whereas strong-field physics naturally involve photon numbers of order $10^{10}$~\cite{rasputnyi_high_2024,kern_single-shot_2026,lyu_generation_2026}. One option is to artificially rescale the relevant parameters, reaching intermediate regimes where numerically tractable quantum optical methods can be used~\cite{wang_high-order_2025,mao_benchmarking_2025,de-la-pena_second-quantized_2025,rivera-dean_erasing_2026}.~However, while such approaches offer qualitative insight into the dynamics and their consequences, they generally fall short at quantitatively assessing the capabilities of working in a strong-field regime.

\begin{figure}
	\centering
	\includegraphics[width=1\columnwidth]{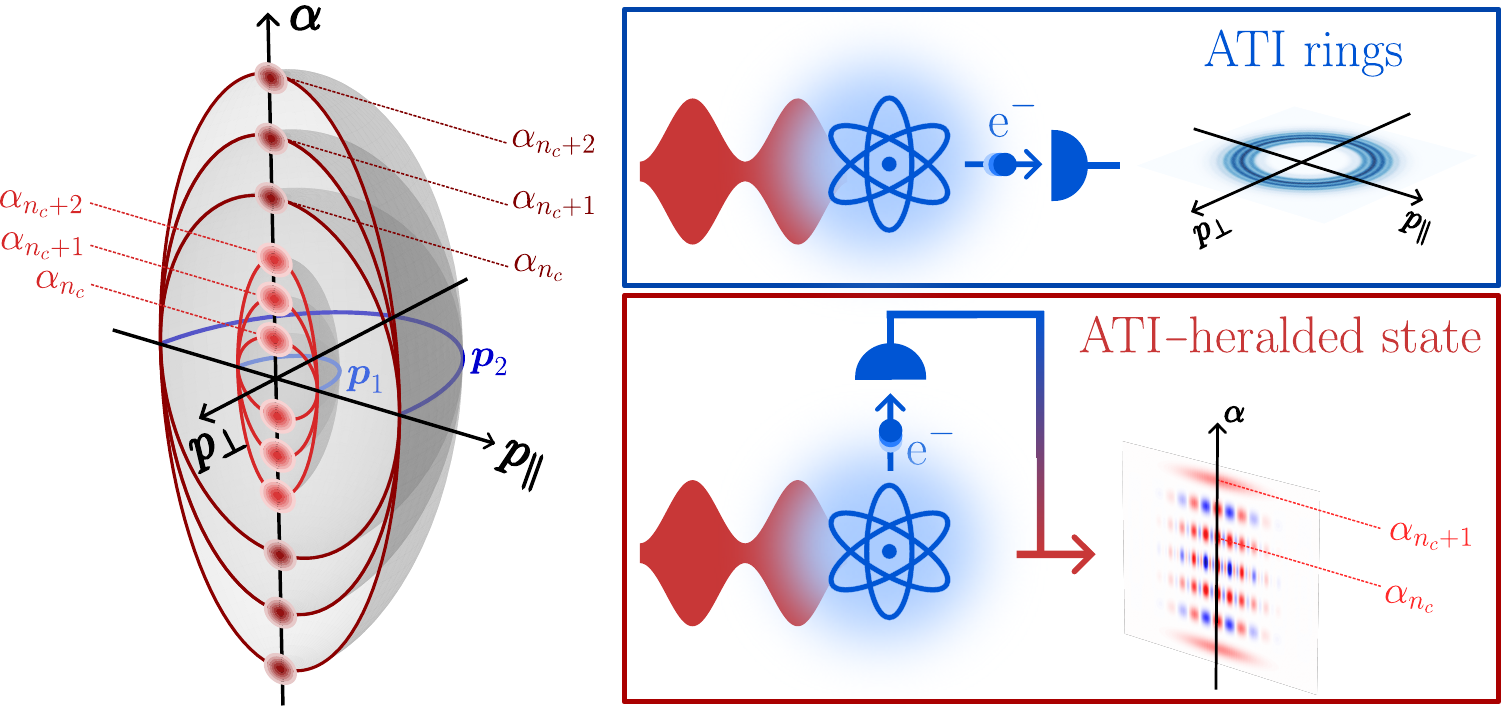}
	\caption{Schematic representation of the optical ATI ellipsoids, where the semiclassical two-dimensional ATI rings in the photoelectron momentum plane extend to ellipsoids once the field amplitude is quantized and correlated with the photoelectron through energy conservation.~Each ATI channel corresponds to a different coherent state amplitude, which fixes its ponderomotive energy, and a given semiclassical ring (in blue) is associated with several such ellipsoids (in gray).~Measuring only the photoelectron, i.e., tracing out the field, yields the usual semiclassical ATI rings.~Using the photoelectron as a heralding measurement projects the field onto a coherent superposition of the channels compatible with the detected momentum, yielding macroscopic optical states with non-Gaussian features.}
	\label{Fig:Scheme}
\end{figure}

Above-threshold ionization (ATI) driven by bright squeezed light provides a clean setting in which to address this challenge.~In ATI, electrons are ionized with energies exceeding the minimum required by their ionization potential~\cite{agostini_free-free_1979,milosevic_above-threshold_2006,becker_plateau_2018} which, for high-intensity, low-frequency driving fields in the tunelling ionization regime~\cite{keldysh_ionization_1965}, the spectrum extends over dozens or even hundreds of photons above threshold~\cite{agostini_free-free_1979,chin_observation_1983,paulus_plateau_1994}.~This discrete structure appears in the photoelectron momentum distribution as rings at momenta associated with the different photon orders~\cite{faisal_multiple_1973,reiss_relativistic_1990,lewenstein_rings_1995}.~Under the use of bright squeezed drivers, these features nevertheless become blurred due to the fluctuations in the ponderomotive energy induced by the large anti-squeezed quadrature uncertainty~\cite{wang_high-order_2023,heimerl_multiphoton_2024,heimerl_driving_2025,singh_interferometrically_2026}.~This spectral blurring, however, is more than a broadening:~owing to the coherent nature of the driving field, several field amplitudes, each with a different ponderomotive energy, can contribute coherently to the same photoelectron energy, and a momentum measurement cannot reveal which one was involved, so the \emph{which-way} information is erased and the contributions interfere.~Heralding on the photoelectron therefore projects the driving field onto a coherent superposition of the corresponding field states, yielding macroscopic optical states with non-Gaussian features~\cite{rivera-dean_erasing_2026}.~However, the macroscopic photon numbers these heralded states have make them hard to characterize quantitatively, so their potential as a quantum resource is unclear, as is how to control it.~Furthermore, the presence of non-Gaussianity after heralding is possible because the electron and the light are entangled, yet experiments typically access only the electron, and it is unknown how much information is lost by not using the light as an active resource.

In this work, we address both questions:~how to quantitatively characterize and control the heralded macroscopic states, and how much information is lost when only the photoelectron is measured.~We introduce an ellipsoid picture of ATI that extends the semiclassical rings to the regime where the field amplitude is quantized and becomes correlated with the photoelectron through energy conservation, with each ATI ring associated with a family of ellipsoids~[Fig.~\ref{Fig:Scheme}].~Exploiting the discrete coherent state structure this picture reveals, we develop an analytically tractable description of the heralded states based on a bosonic encoding~\cite{centrone_gaussian_2026}.~This yields closed-form expressions for their quantum optical and quantum information properties despite their extremely large photon numbers, otherwise inaccessible through direct Fock-based approaches.~We show how these properties are shaped by the polarization of the squeezed driver and discuss the influence of the light-matter coupling parameter in shaping the quantum optical state properties, as well as on the photoelectron probability distribution.~By adding a coherent displacement to the bright squeezed vacuum before the strong-field interaction, we show that the non-Gaussianity of the state can be tuned through a tradeoff between squeezing strength and momentum-space localization of the heralding regions, which differs markedly between amplitude- and phase-squeezed drivers.~We then use the quantum Fisher information to examine the information encoded in the joint light-matter state, and show that photoelectron-only measurements generally access only part of it.~Together, these results suggest non-classically driven ATI as a platform for quantum state engineering and identify light-matter entanglement as a potential resource beyond non-Gaussian state generation.

\section{THEORY BACKGROUND}
This section builds the theoretical framework of this work by introducing ellipsoids in ATI and the Gaussian bosonic encoding used to characterize the generated states.

\subsection{Ellipsoids in above-threshold ionization}
When driven by an infinitely long monochromatic field $\boldsymbol{E}_{\text{cl}}(t)$, ATI is a temporally periodic process where electrons are released every half-cycle, constrained by the field's inversion symmetry.~Within the strong-field approximation~\cite{lewenstein_theory_1994}, this half-cycle symmetry is reflected in the asymptotic photoelectron probability amplitude for momentum $\boldsymbol{p}$, which reads as~\cite{lewenstein_rings_1995}
\begin{equation}\label{Eq:ATI:semic}
	M(\boldsymbol{p})
		= \sum_{n=n_c}^\infty 
			B_n(\boldsymbol{p})
			\delta
				\bigg(
					\dfrac{\boldsymbol{p}^2}{2}
					+ U_p + I_p - n\omega
				\bigg),
\end{equation}
with the corresponding photoelectron momentum probability distribution (PMD) $P(\boldsymbol{p}) = \abs{M(\boldsymbol{p})}^2$.~Here, $U_p = A_0^2/4$ is the ponderomotive energy for a vector potential with amplitude $A_0$, $I_p$ is the atomic ionization potential, and $B_n(\boldsymbol{p})$ is the probability amplitude associated to the $n$th ATI ring, given by
\begin{equation}
	B_n(\boldsymbol{p})
		= \dfrac{1}{T}
			\int^T_0
				\dd \tau\
					\boldsymbol{E}_{\text{cl}}(\tau)
					\cdot 
					\boldsymbol{d}
						\big(
							\boldsymbol{p}
							+ \boldsymbol{A}_{\text{cl}}(\tau)
						\big)
						e^{i\phi(\tau)+i n\omega \tau},
\end{equation}
where $T$ is the field's period, $\boldsymbol{A}_{\text{cl}}(t)$ is the vector potential related to the electric field as $\boldsymbol{E}_{\text{cl}}(t) = -\partial\boldsymbol{A}_{\text{cl}}(t)/\partial t$, and $\phi(t)$ is an action phase whose explicit form depends on the specific form of the applied electric field~(see Supplementary Material~\ref{Sec:SM:Deriv:State}).~Thus, we see that the periodicity of the driving field restricts the electron's net energy exchange to integer multiples of $\omega$, enforced by the Dirac delta functions above, yielding the characteristic ATI rings~\cite{paulus_plateau_1994,lewenstein_rings_1995,becker_plateau_2018}.~In this picture, the photoelectron can be viewed as having exchanged a net count of $n$ photons with the field, where $n_c\equiv \lceil(U_p + I_p)/\omega\rceil$ with $\lceil\cdot\rceil$ denoting the roof function, is the minimum photonic threshold.

In a quantum optical framework, the electric field is no longer described by a classical function $\boldsymbol{E}_{\text{cl}}(t)$ but instead acquires an operational definition given by the field operator
$
	\hat{\boldsymbol{E}}(t)
		= -i \kappa\sum_\mu 
					[\boldsymbol{\epsilon}_\mu
						\hat{a}_\mu e^{-i\omega t}
						-\text{h.c.}
					]
$, where $\boldsymbol{\epsilon}_\mu$ is the polarization unit vector, $\kappa$ represents the light-matter coupling parameter, and $\hat{a}_\mu$ ($\hat{a}^\dagger_\mu$) is the annihilation (creation) operator acting on mode $\mu$.~Thus, by quantizing the electromagnetic field, the state of light ceases to be a fixed classical parameter and instead becomes an active, dynamical degree of freedom.~In this context, ATI processes become particularly rich when driven by optical states whose field amplitudes fluctuate over ranges large enough to significantly alter the ponderomotive energy $U_p$.~A particularly interesting example, central to this work, are bright squeezed vacuum states, generally given by $\ket{\Phi} = \hat{S}_\mu(r) \ket{0}$, where $\hat{S}_\mu(r)$ denotes the squeezing operator acting on the polarization mode $\mu$, with $r$ the squeezing parameter quantifiying the reduction (increase) of the variance of the squeezed (antisqueezed) quadrature with respect to the vacuum. The \emph{brightness} feature defining these states lies in their exceptionally high mean photon number~\cite{spasibko_multiphoton_2017,manceau_indefinite-mean_2019}, which can easily exceed the $10^{10}$ photons~\cite{spasibko_multiphoton_2017,manceau_indefinite-mean_2019,rasputnyi_high_2024,kern_single-shot_2026,lyu_generation_2026}, and therefore capable to drive strong-field processes in matter~\cite{rasputnyi_high_2024,lemieux_photon_2025,tzur_measuring_2025,jiang_nonlinear_2026}.~Under such extreme conditions, these states can be expanded in the coherent state basis along a single quadrature as~\cite{rivera-dean_emergence_2026}
\begin{equation}
	\ket{\Phi(t_0)}
		=\int_{\mathbbm{R}} \dd \alpha\
				c(\alpha;r) \ket{\alpha}_\mu,
\end{equation}
where, due to their Gaussian nature, the corresponding probability amplitude reads
\begin{equation}
	\ c(\alpha;r)\equiv \sqrt{\dfrac{[1+\sigma]^{\frac12}}{\pi\sigma}} \exp[-\dfrac{\alpha^2}{\sigma}],
\end{equation}
with $\sigma = e^{2r}-1$.~Then, in the asymptotic $t\to\infty$ regime, the conditional optical state obtained upon heralding a photoelectron with momentum $\boldsymbol{p}$ reads~\cite{rivera-dean_erasing_2026}
\begin{equation}\label{Eq:heralded:state}
	\ket{\Phi(\boldsymbol{p})}
		= \int_{\mathbbm{R}} \dd \alpha\
				c(\alpha;r) M(\boldsymbol{p};\alpha)
					\ket{\alpha}_\mu,
\end{equation}
where $M(\boldsymbol{p};\alpha)$ is the ATI amplitude evaluated at a vector potential strength $A_\alpha = 2\kappa \alpha/\omega$, with associated ponderomotive energy $U_{p,\alpha} = A_\alpha^2/4$.

From Eq.~\eqref{Eq:ATI:semic}, one can see that $M(\boldsymbol{p};\alpha)$ is a highly non-Gaussian function of $\alpha$, thereby breaking the initial Gaussian nature of the initial driving field in Eq.~\eqref{Eq:heralded:state}. Thus, photoelectron heralding acts as a non-Gaussian filter on the optical state~\cite{rivera-dean_erasing_2026}, yielding a discrete coherent state superposition of the form (see Supplementary Material~\ref{Sec:SM:Deriv:State})
\begin{equation}\label{Eq:ATIh:discrete}
	\ket{\Phi(\boldsymbol{p})}
		= \! \sum_{n=n_c}^\infty\!
			\Big[
				C_n(\boldsymbol{p};\alpha_n)
					\ket{\alpha_n}_{\mu}
				+ C_n(\boldsymbol{p};-\alpha_n)
					\ket{-\alpha_n}_{\mu}\!
			\Big],
\end{equation}
where $C_n(\boldsymbol{p};\alpha_n) \propto c(\alpha_n;r)B_n(\boldsymbol{p};\alpha_n)/\abs{\alpha_n}$, with $n_c = \lceil(\boldsymbol{p}^2/2 + I_p)/\omega\rceil$, and coherent state amplitudes constrained by energy conservation
\begin{equation}\label{Eq:ellipsoids}
	\dfrac{p_{\parallel}^2}{2}
		+ \dfrac{p_{\perp}^2}{2}
		+ \dfrac{\kappa^2\alpha_n^2}{\omega^2}
			= n\omega - I_p,
\end{equation}
where $p_{\parallel}$ and $p_{\perp}$ denote the momentum components parallel and perpendicular to the field's polarization direction, respectively.

\begin{figure}
	\centering
	\includegraphics[width=1\columnwidth]{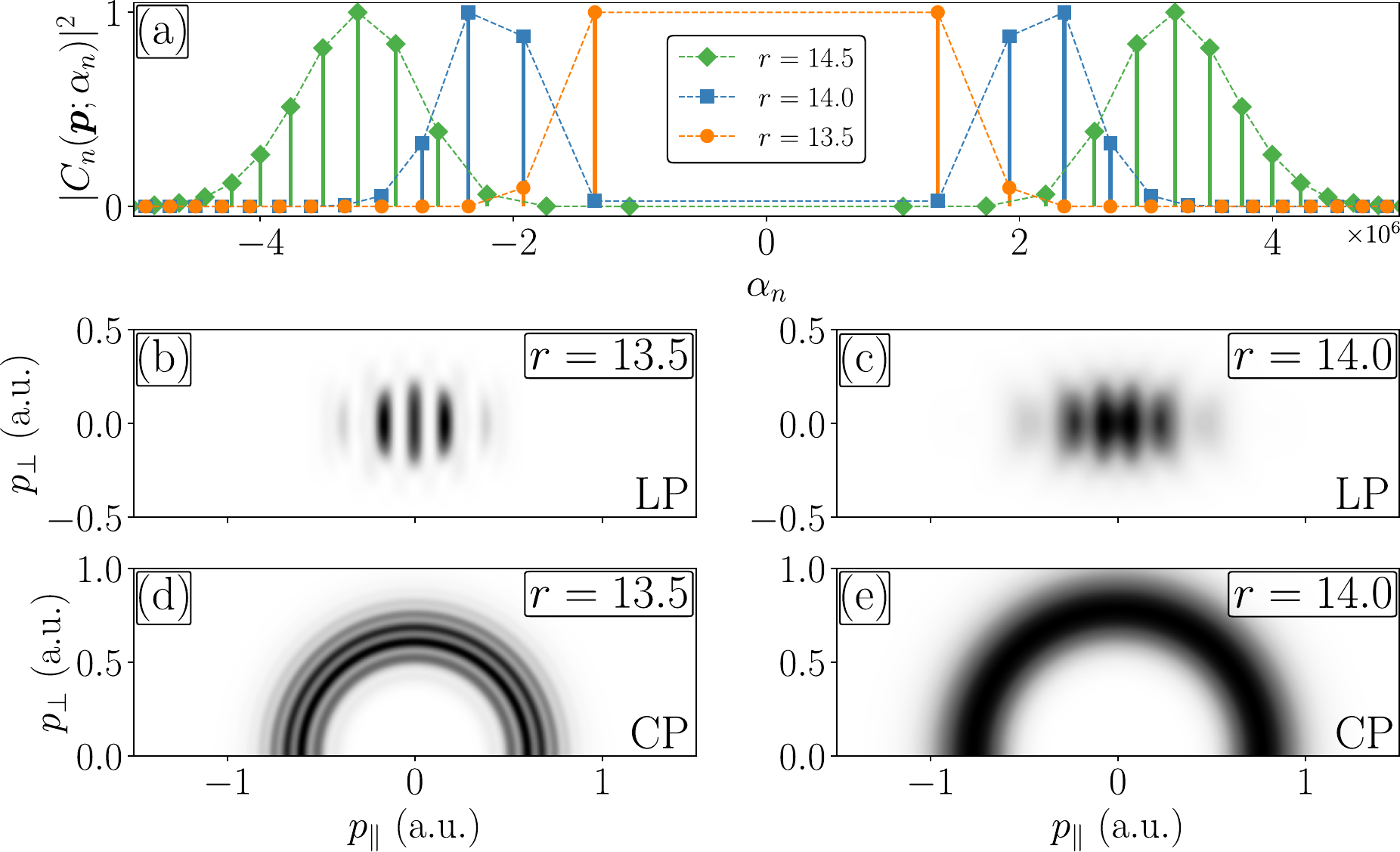}
	\caption{(a) Probability amplitudes weighting the coherent states in the superposition of Eq.~\eqref{Eq:ATIh:discrete}, after ATI driven by BSV light with different squeezing strengths.~Here, squeezing is applied to a circularly polarized mode, and the heralded momentum $\boldsymbol{p}$ is chosen to maximize the heralding probability.~(b),(c) Photoelectron probability distributions obtained with squeezing applied to a linearly polarized mode (LP).~(d),(e) Photoelectron probability distributions obtained with squeezing applied to a circularly polarized mode (CP). In all cases, $\omega= 0.057$ a.u.~and $I_p=0.5$ a.u., corresponding to hydrogen.}
	\label{Fig:Coeffs:&:PMDs}
\end{figure}

Consequently, the semiclassical ATI rings in $(p_\parallel,p_{\perp})$-space [$\boldsymbol{p}$ plane in Fig.~\ref{Fig:Scheme}], generalize to ellipsoidal energy shells in the extended $(p_\parallel,p_\perp,\alpha)$-space where, for a heralded momentum $\boldsymbol{p}$, each contributing ATI channel $n$ maps to a distinct amplitude $\alpha_n$, and therefore vector potential $A_{\alpha_n}$.~Because $c(\alpha,r)$ broadens with higher $r$, stronger squeezing opens more ATI channels in the ATI-heralded state~[Fig.~\ref{Fig:Coeffs:&:PMDs}~(a)].~For atomic systems ($\kappa \sim 10^{-8}$ a.u.), these amplitudes $\alpha_n$ lie deep in the macroscopic regime ($\alpha_n \propto \omega/\kappa\sim 10^{6})$ where the distance between consecutive states is $\abs{\alpha_{n+1}-\alpha_n} = \simeq \omega^{3}/[\kappa^2(\alpha_{n+1}+\alpha_n|)]\sim10^5$ (see Supplementary Material~\ref{Sec:SM:Bos:Enc}).~Their mutual overlap is therefore negligible, meaning that the final photoelectron distribution $P(\boldsymbol{p})$ reduces to an incoherent sum over distinct ATI channels~\cite{lyu_effect_2025,mao_benchmarking_2025}, that is,
\begin{equation}\label{Eq:PMD}
	P(\boldsymbol{p})
		= \sum_{n=n_c} 
				\Big[
					\abs{C_n(\boldsymbol{p};\alpha_n)}^2
					+\abs{C_n(\boldsymbol{p};-\alpha_n)}^2
				\Big],
\end{equation}
As $r$ grows, the superposition of multiple channels with distinct ponderomotive energy progressively washes out the characteristic ATI interference fringes, as displayed in Fig.~\ref{Fig:Coeffs:&:PMDs}~(b)-(c) for linearly polarized squeezing, and in Fig.~\ref{Fig:Coeffs:&:PMDs}~(d)-(e) for circularly polarized squeezing.

\subsection{Efficient encoding of macroscopic coherent state superpositions}
The macroscopic nature of the states in Eq.~\eqref{Eq:ATIh:discrete}, while relevant from a quantum optical and informational perspective~\cite{walschaers_non-gaussian_2021}, also makes them extremely difficult to characterize numerically.~More broadly, strong-field interactions in atomic systems involve driving fields with mean photon numbers on the order of $10^{10}$ and even higher, rendering numerical approaches based on standard Fock state expansions computationally intractable.~Existing methods circumvent this by artificially scaling $\kappa$ from $10^{-8}$ a.u., up to the $10^{-3}$ a.u.~regime~\cite{wang_high-order_2025,mao_benchmarking_2025,de-la-pena_second-quantized_2025,rivera-dean_erasing_2026};~however, while providing good insights, this shift can distort key quantum optical properties, a limitation that becomes particularly evident in Eq.~\eqref{Eq:ATIh:discrete}.~Specifically, because the physical field strengths $E_{\alpha_n} = 2 \kappa \alpha_n$ associated with each ATI channel are strictly fixed by energy conservation, rescaling $\kappa$ is equivalent to stretching or shrinking an elastic ruler while keeping the marks fixed:~the same physical fields end up represented by artificially shifted coherent state amplitudes $\alpha_n$, distorting their relative phase-space separation and, consequently, the coherence properties between ATI channels (see Supplementary Material~\ref{Subsec:SM:kappa}).

To avoid this, while taking advantage of the discrete nature of Eq.~\eqref{Eq:ATIh:discrete} and the Gaussian character of the superposed states, we characterize the ATI-heralded states using a Gaussian bosonic encoding~\cite{centrone_gaussian_2026}.~For a fixed photoelectron energy $\mathcal{E} = \boldsymbol{p}^2/2$, the resulting ATI-heralded states lie in the subspace spanned by the Gaussian set $\mathcal{B}_{\mathcal{E}} = \{\ket{-\alpha_n}_\mu,\ket{\alpha_n}_\mu\}^{N}_{n=n_c}$.~Formally, the encoding requires this set to be finite~\cite{centrone_gaussian_2026}, whereas Eq.~\eqref{Eq:ATIh:discrete} contains infinitely many terms.~However, since the amplitudes $C_n(p;\pm \alpha_n)$ decay exponentially with $n$, we can truncate the superposition at a finite $N$ such that the discarded contribution is negligible and the truncated states are indistinguishable from the exact ones within numerical precision~\footnote{In practice, we fix $N-n_c = 100$ which is sufficient to represent Eq.~\eqref{Eq:ATIh:discrete} for the squeezing parameters under consideration and the chosen momentum grids.}.~Importantly, this is a truncation in the number of Gaussian branches rather than in Fock space, i.e., its convergence is set by the decay of the coefficients and is independent of the photon number of each branch, which is treated exactly.~Thus, expressing the elements of $\mathcal{B}_{\mathcal{E}}$ as a row vector
\begin{equation}
\varPhi 
	= \big[\!
			\ket{-\alpha_{N}}_\mu,
			 \cdots, \ket{-\alpha_{n_c}}_\mu,\ket{\alpha_{n_c}}_\mu,
			  \cdots, \ket{\alpha_N}_\mu\!
		\big],
\end{equation}
an orthonormal set is constructed as $\bar{\varPhi} = \varPhi \mathsf{G}^{-1/2}$, where $\mathsf{G}$ is the Gram matrix with entries $\mathsf{G}_{j,k} = \braket{\alpha_j}{\alpha_k}$.~Thus, in this orthonormal basis, Eq.~\eqref{Eq:ATIh:discrete} takes the compact form
\begin{equation}\label{Eq:efficient:encoding}
 	\ket{\Phi(\boldsymbol{p})} =\bar{\varPhi} \mathsf{G}^{1/2} \mathsf{c},
\end{equation}
where $\mathsf{c}$ is a row vector encapsulating the amplitudes in Eq.~\eqref{Eq:ATIh:discrete}, thereby enabling a direct linear-algebraic computation of quantum optical observables and quantum information measures.

\begin{figure}
	\centering
	\includegraphics[width=1\columnwidth]{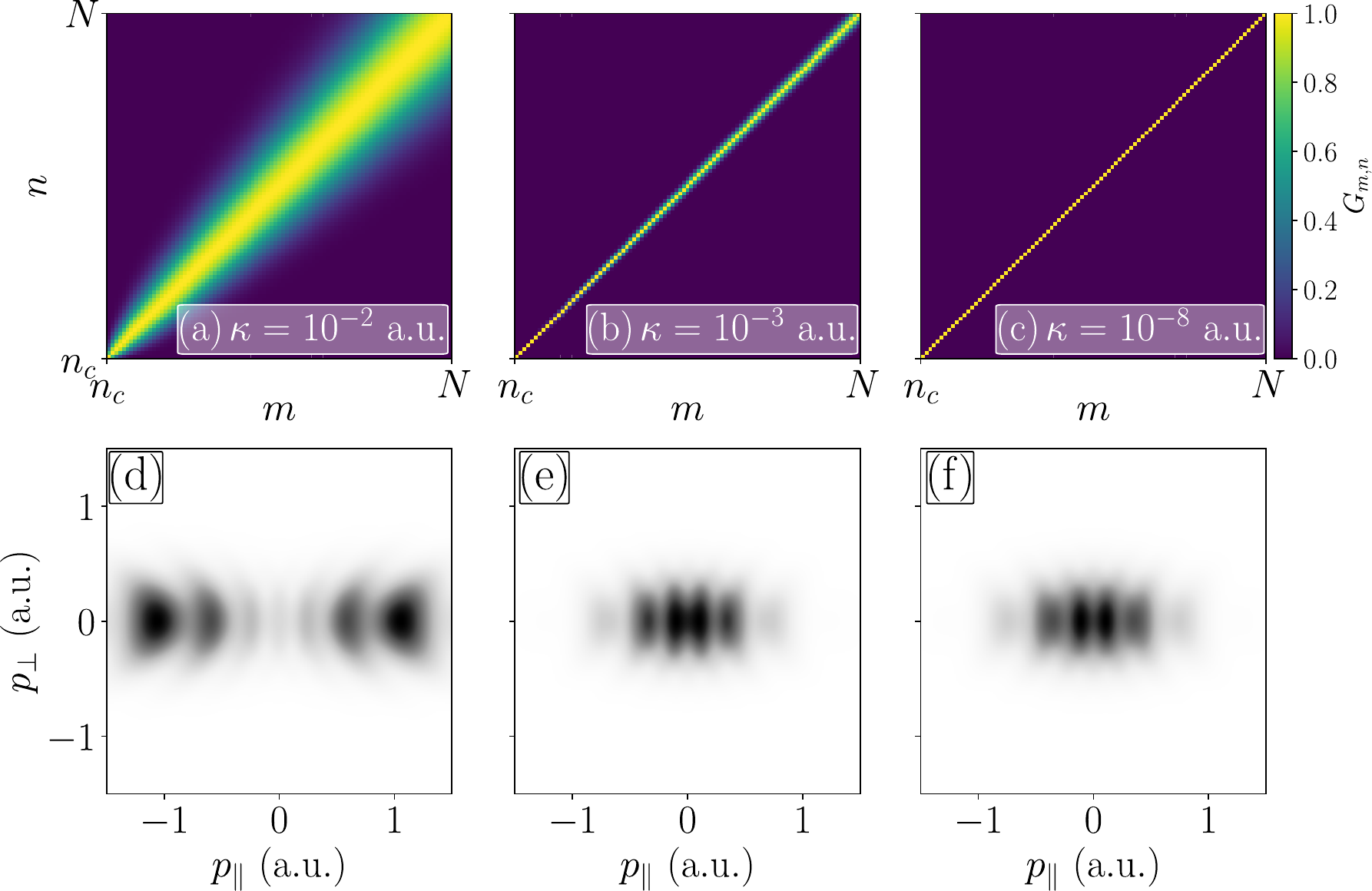}
	\caption{(a)-(c) Gram matrices (upper diagonal) obtained for different values of the coupling parameter $\kappa$.~(d)-(f) Corresponding photoelectron probability distributions obtained for the same values of $\kappa$, when applying the squeezing to a linearly polarized mode, with the driving field intensity fixed at $I_{\text{squ}} = \kappa^2 \sinh[2](\xi) \simeq 6.43 \times 10^{11}$ W/cm$^2$, corresponding to $r = 14$ for $\kappa = 10^{-8}$ a.u.~In all cases, $\omega= 0.057$ a.u.~and $I_p=0.5$ a.u., corresponding to hydrogen.}
	\label{Fig:G:matrix}
\end{figure}

One can see from Eq.~\eqref{Eq:efficient:encoding} that all phase-space information is encoded in the $\mathsf{G}$ matrix, while the coefficients in $\mathsf{c}$ are determined by the underlying physics, namely how the ATI process develops.~Thus, the influence of $\kappa$ on the quantum optical state enters entirely through the behavior of the Gram matrix, as shown in Fig.~\ref{Fig:G:matrix}~(a)-(c). As $\kappa$ increases, the coherent states dictated by Eq.~\eqref{Eq:ellipsoids} move closer together in phase-space, rendering $\mathsf{G}$ increasingly non-diagonal.~This shift directly impacts the resulting PMDs~[Fig.~\ref{Fig:G:matrix}~(d)-(f)], calculated here by fixing the the driving field intensity $I_{\text{squ}} = \kappa^2 \sinh[2](r)$ and adjusting $r$ according to $\kappa$.~For sufficiently big values of $\kappa$, the off-diagonal terms of the Gram matrix severely distort the photoelectron probability distribution.~However, because the underlying physics encoded in $\mathsf{c}$ remains unchanged due to maintaining $I_{\text{squ}}$ fixed, the fundamental symmetry properties of the distribution are preserved, and the profile converges to a stationary form already at $\kappa = 10^{-3}$ a.u., consistent with values used in related analyses~\cite{wang_high-order_2025,mao_benchmarking_2025}.~In what follows, we fix $\kappa = 10^{-8}$ a.u., as appropriate for atomic systems in free space~\cite{rivera-dean_light-matter_2022}, unless otherwise stated.

\section{RESULTS}
In what follows, using the formalism presented above, we present and discuss different figures of merit to characterize the capabilities, limitations and relevance of the generated states.~In all cases, we consider hydrogen atoms, with $I_p = 0.5$ a.u.

\subsection{Non-Gaussian distance}
Given the non-Gaussian structure of the ATI-heralded states in Eq.~\eqref{Eq:ATIh:discrete}, a particularly relevant quantity for characterizing the generated states is the non-Gaussian distance $\delta_{\text{nG}}$~\cite{genoni_quantifying_2008}, defined as
\begin{equation}
	\delta_{\text{nG}}(\hat{\rho})
		= S\big(\hat{\rho}\vert\!\vert \tau(\hat{\rho})\big),
\end{equation}
that is, as the quantum relative entropy distance between the state of interest $\hat{\rho}$ and a reference Gaussian state $\tau(\hat{\rho})$ having the same first- and second-order moments as $\hat{\rho}$.~Thus, $\delta_{\text{nG}}$ quantifies the distance of $\hat{\rho}$ from the set of Gaussian states, with $\delta_{\text{nG}} = 0$ for a Gaussian state. Furthermore, since the states considered here are pure, Hudson's theorem implies that any non-zero $\delta_{\text{nG}}$ is accompanied by Wigner negativity, and therefore certifies the non-classicality of the generated states~\cite{hudson_when_1974}. Since the input states are pure, the non-Gaussian distance reduces to (see Supplementary Material~\ref{Sec:SM:GD})
\begin{equation}
	\delta_{\text{nG}}
			= \bigg[
				\nu+\dfrac{1}{2} 
			\bigg]
				\ln\bigg[
						\nu+\dfrac{1}{2}
					\bigg]
			- \bigg[
					\nu-\dfrac{1}{2} 
				\bigg]
				\ln\bigg[
						\nu-\dfrac{1}{2}
					\bigg],
\end{equation}
where, for the ATI-heralded states considered here, we find
\begin{equation}
	\nu
		= \sqrt{
				\dfrac{1}{4\mathcal{N}}
				\sum_{n}
					\abs{\mathsf{c}_n}^2
						(4\alpha_n^2+1)
					-\dfrac{2}{\mathcal{N}^2} \bigg[
							\!\sum_n \abs{\mathsf{c}_n}^2\alpha_n\!
						\bigg]^2
				},
\end{equation}
with $\mathcal{N}$ a normalization constant.

\begin{figure}
	\centering
	\includegraphics[width=1\columnwidth]{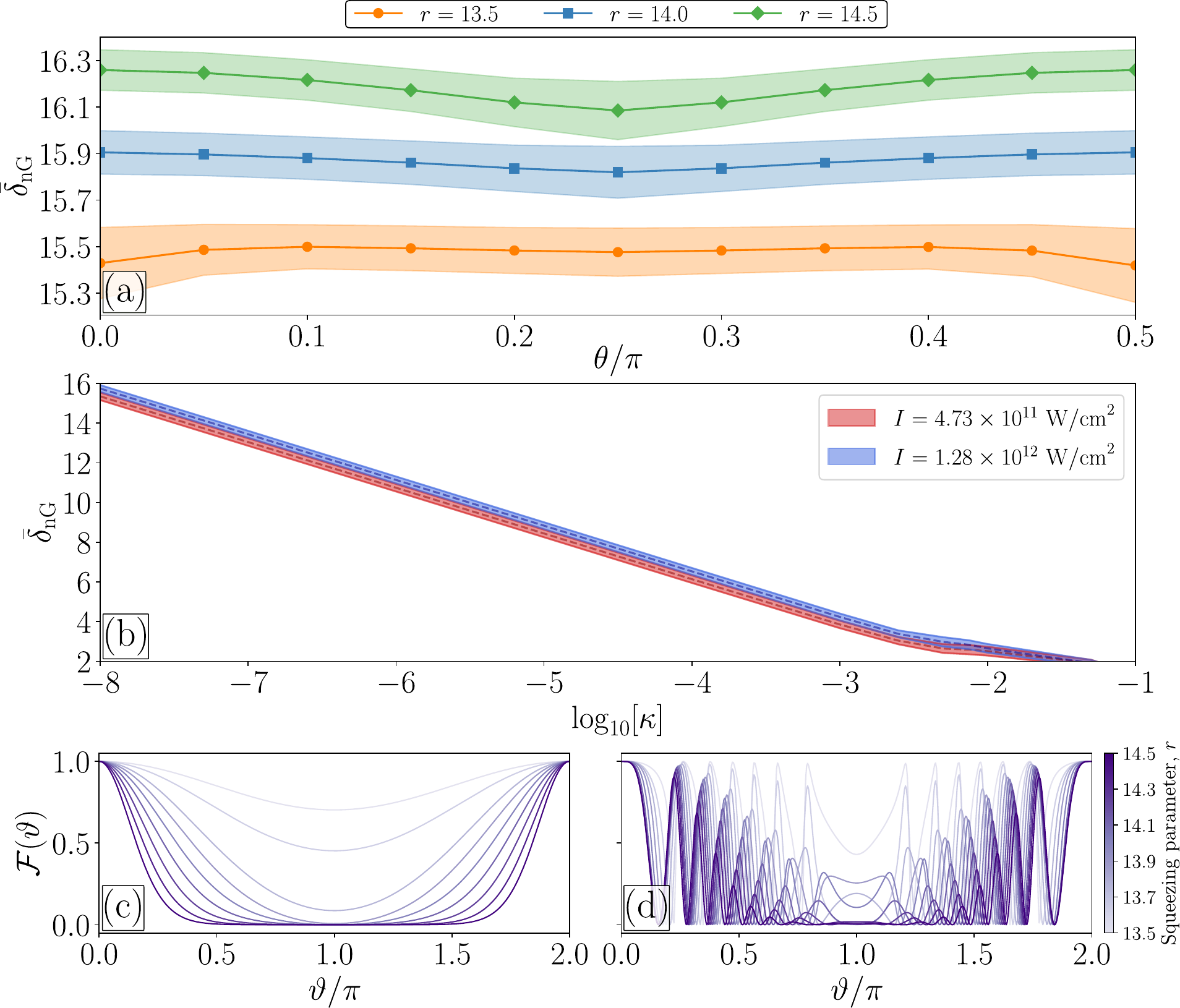}
	\caption{(a),(b) Average non-Gaussian distance (solid curves) over a grid of momentum $p_\mu \in [-1.5,1.5]$ a.u. ($\mu = \parallel,\perp$), with the shaded regions representing the corresponding standard distribution, for various squeezing strengths.~In (a), $\kappa = 10^{-8}$ a.u. is fixed, and the results are shown as a function of the squeezed-mode polarization.~In (b), the squeezing intensity $I_{\text{squ}} = \kappa^2 \sinh[2](r)$ is held constant, and the results are shown as a function of $\kappa$, with $r$ adjusted accordingly.~(c),(d) Fidelity of the generated states around an ATI ring of fixed photoelectron energy as a function of the propagation direction, characterized by $\vartheta$, for squeezing ($\kappa = 10^{-8}$ a.u.) applied to a circular and linear polarized mode, respectively In all cases, $\omega= 0.057$ a.u., and $I_p=0.5$ a.u., corresponding to hydrogen.}
	\label{Fig:GD:&:Fid}
\end{figure}

Figure~\ref{Fig:GD:&:Fid}~(a) shows $\delta_{\text{nG}}$ as a function of the squeezed polarization mode, parameterized by the angle $\theta$, such that the ellipticity is $1-\lvert\cos(2\theta)\rvert \in [0,1]$, with the limiting cases corresponding to linear and circular polarization, respectively.~Here, we average $\delta_{\text{nG}}$ over a grid of momenta $p_\mu \in [-1.5,1.5]$ a.u.~($\mu = \parallel,\perp)$, with the solid curve representing the mean value and the shaded region the standard deviation; the corresponding momentum-resolved $\delta_{\text{nG}}$ is shown in Supplementary Material~\ref{Sec:SM:GD}.~For all polarization values, the non-Gaussianity of the state remains large and robust, with values around $\delta_{\text{nG}} \sim 15$, an order of magnitude larger than what is typically achieved with low-photon-number quantum optical sources~\cite{genoni_quantifying_2010}. This behavior is consistent with the strong-field nature of the state since, for $\nu \gg 1$, $\delta_{\text{nG}} \simeq 1 + \tfrac12 \log(\Delta n)$ with $\Delta n$ the photon number variance, primarily determined by the squeezing strength $r$ of the initial driving field, which sets the number of ATI channels contributing to the state~[Fig.~\ref{Fig:Coeffs:&:PMDs}~(a)], i.e., the number of coherent states contributing to Eq.~\eqref{Eq:ATIh:discrete}. By contrast, the polarization of the squeezed state has little effect on $\Delta n$, dictating how electrons propagate after ionization.~The coupling parameter $\kappa$, in turn, controls the phase-space separation between the coherent state components, with larger $\kappa$ reducing this separation and, at a fixed driving field intensity, consequently reducing the required mean photon number and the amount of non-Gaussianity~[Fig.~\ref{Fig:Coeffs:&:PMDs}~(b)].

Although the squeezed-mode polarization barely influences the non-Gaussianity of the generated states, it strongly affects the angular structure of the ATI emission, thus influencing the complex coefficients of the coherent state components in Eq.~\eqref{Eq:ATIh:discrete}.~To quantify this angular dependence, in Fig.~\ref{Fig:GD:&:Fid}~(c) and (d) we fix the photoelectron energy to $\boldsymbol{p}_0^2/2$, and define $\boldsymbol{p}_0(\vartheta) = (p_0 \cos(\vartheta),p_0\sin(\vartheta))$, from which we compute the fidelity 
\begin{equation}
	\mathcal{F}(\vartheta) 
    = \vert\!\braket{\Phi(\boldsymbol{p}(\vartheta))}{\Phi(\boldsymbol{p}(0))}\!\vert^2
    = \lvert\mathsf{c}_{\vartheta}^\dagger G \mathsf{c}_0\rvert^2,
\end{equation}
as $\vartheta$ is varied at fixed $p_0$.~For the circularly polarized case in panel (c), we set $p_0 = \vert\text{arg max}_{p_0}[P(\boldsymbol{p})]\vert$, given that the circularly polarized nature of the driver imposes a non-zero most-probable electron momentum because the two orthogonal components of the electric field vector never vanish simultaneously (see Supplementary Material~\ref{Sec:SM:Fidelity}).~This is not the case for the linearly polarized scenario in panel (d), where at large enough squeezing the maximum probability peaks at $p_0=0$~[Fig.~\ref{Fig:Coeffs:&:PMDs}~(c) and (d)], thereby leading to a trivial $\boldsymbol{p}_0(\vartheta)=\boldsymbol{0}$.~Thus, for linear polarization, we therefore set $p_0 = 0.5$ a.u., well within the direct ATI regime, although other values of $p_0$ produce the same qualitative behavior.

The contrasting angular dependence reflects the intrinsically different emission patterns of the two driving configurations.~Circularly polarized fields drive photoelectrons nearly isotropically, since the electric field vector sweeps through all in-plane directions over a cycle, whereas linearly polarized fields favor emission along a fixed axis, making the heralded state more sensitive to $\vartheta$.~Consequently, squeezing a circularly polarized mode yields fidelities that decay smoothly with $\vartheta$ and more sharply for larger squeezing, since $\abs{C(\boldsymbol{p}(\vartheta);\alpha_n)}$ remains constant while the relative phases between the $\alpha_n$ branches varies with $\vartheta$.~Squeezing a linearly polarized mode instead produces fidelities that oscillate strongly as $\vartheta$ varies, with the oscillation amplitude shrinking as squeezing increases.

\subsection{A non-Gaussianity engineering tradeoff: on the influence of coherent offsets}
Beyond angular dependence, another crucial aspect for the heralding success is momentum resolution.~Since the structure of the ATI-heralded states, defined by $\text{Span}[\mathcal{B}_{\mathcal{E}}]$, is strictly tied to the heralded photoelectron energy $\mathcal{E}$, any finite resolution limits the purity of the heralded state, this effect becoming particularly relevant in the infinitely long pulse regime considered in this work.~More specifically, the minimum photoelectron energy resolution $\delta \mathcal{E}$ required to resolve a perturbation $\epsilon$ of the ATI-heralded state scales as $\delta \mathcal{E} \propto 2\kappa\sqrt{\epsilon}/\omega$ (see Supplementary Material~\ref{Sec:SM:Fidelity}) such that, for atomic systems, a perturbation of $\epsilon = 0.1$ requires $\delta \mathcal{E} \sim 10^{-7}$ a.u.~\footnote{This, however, can be understood as a fundamental limit, as for finite pulses the ATI peaks acquire a finite energy width that translates into a width around each of the $\alpha_n$ in the superposition; see Supplementary Material~\ref{Sec:SM:Fidelity}.}, far below typical experimental resolutions of $10^{-3}-10^{-4}$ a.u.~\cite{dura_ionization_2013}.~As the squeezing strength increases, this constraint grows even more severe, since the expanding number of contributing ATI channels renders the photoelectron probability distribution progressively less localized in momentum~[Fig.~\ref{Fig:Coeffs:&:PMDs}~(b)-(d)], making adjacent momentum values increasingly difficult to distinguish.

\begin{figure}
	\centering
	\includegraphics[width=1\columnwidth]{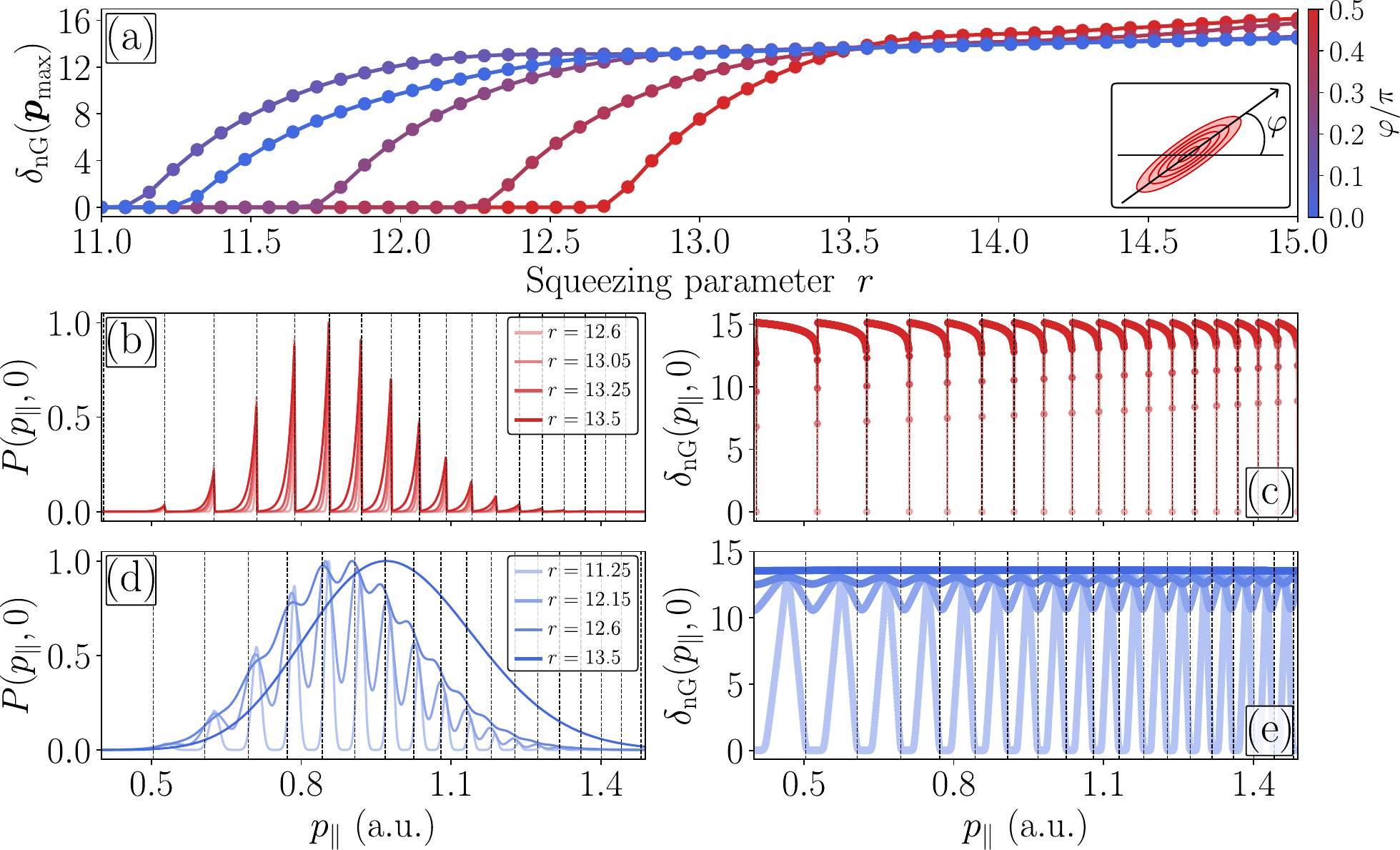}
	\caption{(a) Non-Gaussian distance as a function of the squeezing strength for displaced squeezed states, as the squeezing orientation varies from $\varphi = 0$ (phase squeezing) to $\varphi = \pi/2$ (amplitude squeezing) [see inset].~Here, $\boldsymbol{p}_{\text{max}}$ is chosen as the momentum corresponding to the semiclassical ATI ring of the unsqueezed state with the highest heralding probability.~(b),(d) Photoelectron probability distribution along the $p_{\perp} = 0$ axis for amplitude and phase squeezing, respectively. (c),(e) Non-Gaussian distance as a function of $p_{\parallel}$ for $p_\perp = 0$, for amplitude and phase squeezing, respectively.~In all cases, squeezing is applied to a circularly polarized mode, $\omega= 0.057$ a.u., $\kappa = 10^{-8}$ a.u., and $I_p=0.5$ a.u., corresponding to hydrogen.}
	\label{Fig:Comp:Ph:to:Amp}
\end{figure}

A way to make the relevant heralding regions more readily identifiable is to establish well-defined momentum reference regions around which non-Gaussianity develops as $r$ increases.~We achieve this by introducing a coherent state offset to the initial bright squeezed vacuum, i.e., by considering a displaced squeezed vacuum $\ket{\Phi} = \hat{D}_\mu(\alpha_0)\hat{S}_\mu(\xi)\ket{0}$ as driving field, where $\hat{D}_\mu(\alpha_0)$ is a displacement operator acting on the polarization mode $\mu$, with $\alpha_0 = \abs{\alpha_0}e^{i\varphi}$ sufficiently large to support ATI events on its own, that is, in the absence of squeezing ($\abs{\alpha_0}\sim 10^6$).~The angle $\varphi$, defined with respect to the quadrature along which the state is antisqueezed [Fig.~\ref{Fig:Comp:Ph:to:Amp}~(a), inset], determines whether the state is phase-squeezed ($\varphi = 0$) or amplitude-squeezed ($\varphi = \pi/2$). Under these conditions, the elements of $\mathcal{B}_{\mathcal{E}}$ become (see Supplementary Material~\ref{Sec:SM:displaced})
\begin{equation}
	\varPhi
	= \hat{D}_\mu(\alpha_0)
	\big[\!
		\ket{-\alpha_{N}}_\mu,
		\cdots, \ket{-\alpha_{n_c}}_\mu,\ket{\alpha_{n_c}}_\mu,
		\cdots, \ket{\alpha_N}_\mu\!
	\big],
\end{equation}
with the heralded ATI states expressed as in Eq.~\eqref{Eq:efficient:encoding}, while the elements of $\mathsf{c}$ get displaced in $\alpha$ by $\alpha_0$, i.e., $C_n(\boldsymbol{p};\alpha_0\pm \alpha_n)$.~The overall structure of the superposition remains the same, but the coherent offset modifies the relation between the photoelectron energy and the contributing coherent state amplitudes.~In particular, the ATI ellipsoids in Eq.~\eqref{Eq:ellipsoids} acquire an explicit dependence on $\alpha_0$,
\begin{equation}\label{Eq:ellipsoids:coherent}
	\dfrac{p_{\parallel}^2}{2}
		+ \dfrac{p_{\perp}^2}{2}
			+ \dfrac{\kappa^2 (\alpha_n + \alpha_0 \cos(\varphi))^2}{\omega^2}
	= n\omega-I_p - \dfrac{\kappa^2\alpha_0^2\sin[2](\varphi)}{\omega^2},
\end{equation}
which reduces, for $\alpha_n=0$, to the semiclassical ATI-energy conservation rule associated with the coherent contribution alone.

Figure~\ref{Fig:Comp:Ph:to:Amp}~(a) shows the non-Gaussian distance as a function of $r$ for various values of $\varphi$.~Here, we restrict the heralding to photoelectron momenta matching the semiclassical ATI rings generated by the coherent offset alone, and selecting the ring yielding the maximum heralding probability.~Thus, the presence of the coherent offset $\alpha_0$ allows the ATI-heralded states to approach the Gaussian set when heralding at the semiclassical ATI rings.~More specifically, we find the presence of a threshold squeezing strength $r_{\text{th}}$ above which the ATI-heralded states begin to display pronounced non-Gaussian features, with the threshold generally increasing when transitioning from phase-squeezed (bluish curves) to amplitude-squeezed (reddish curves) configurations.~Below these threshold values, the heralding operation instead leaves the quantum optical state virtually identical to the input displaced BSV states.

The distinct behavior of the two squeezing configurations, as well as their underlying physical origin, becomes clearer by examining their photoelectron probability distributions, shown in Figs.~\ref{Fig:Comp:Ph:to:Amp}~(b) and (d).~Here, the vertical dashed lines mark the ATI peaks generated by the coherent offset alone.~For amplitude squeezing [panel (b)], these peaks remain sharply localized even for squeezing strengths well above the non-Gaussianity threshold ($r_{\text{th}}\simeq 12.6$), exhibiting only marginal broadening as $r$ increases.~In contrast, for phase squeezing, the peaks broaden significantly and are progressively shifted as soon as the squeezing strength exceed the threshold ($r_{\text{th}}\simeq 11.25$), eventually merging with neighboring structures at values for which the amplitude-squeezed peaks remain clearly resolved while exhibiting comparable non-Gaussianity ($r_{\text{th}}\simeq 13.5$).

This difference originates from the distinct fluctuations of the field amplitude and phase in the two squeezing configurations.~For amplitude squeezing, the field amplitude is well defined at the expense of enhanced phase fluctuations.~Since the ATI-ring positions are determined by the ponderomotive energy and are insensitive to the field phase, these enhanced phase fluctuations have little effect on the position of the peaks.~The small broadening observed in this case instead arises because, at the extremely large squeezing strengths considered here, different contributing ATI channels correspond to slightly different ponderomotive energies. In  contrast, phase squeezing suppresses phase fluctuations at the expense of enhanced amplitude fluctuations, which directly translate into fluctuations of the ponderomotive energy and hence into more pronounced displacement and broadening of the peaks.~This difference is reflected in Eq.~\eqref{Eq:ellipsoids:coherent}: for amplitude squeezing, the ponderomotive contribution scales as $\alpha_0^2+\alpha_n^2$, whereas for phase squeezing it scales as ($\alpha_n + \alpha_0)^2$, with the additional cross-terms making the ATI structure more sensitive to fluctuations of the field amplitude.~Consequently, smaller squeezing strengths are sufficient for phase-squeezed states to deviate from the Gaussian regime, while amplitude squeezing preserves the characteristic semiclassical ATI structure over a significantly broader range of squeezing strengths.~This underscores the potential of amplitude squeezing for practical heralding, where substantial non-Gaussianity can be generated near the semiclassically expected ATI rings while keeping the corresponding detection probabilities sharply localized.

Finally, we emphasize the key structural differences between the heralded states generated when heralding on momentum values away from the semiclassical ATI rings, or equivalently when using BSV sources instead of their displaced versions, versus those generated near them. Away from the rings, the heralded states are composed of superpositions of the form $\abs{C}(\ket{\alpha_n} + e^{i n\pi} \ket{-\alpha_n})$, forming an optical Schrödinger-cat-like superposition with high values of $\delta_{\text{nG}}$. At the ATI rings, however, there exists an integer $n^*$ for which $\alpha_{n^*} \in \mathcal{B}_{\mathcal{E}}$ satisfies $\ket{\alpha_{n^*}} = \ket{\alpha_0}$, with this coherent state component becoming the dominant contribution to the superposition at the precise center of the ATI peaks, leading to the minima in $\delta_{\text{nG}}$ seen in Figs.~\ref{Fig:Comp:Ph:to:Amp}~(c) and (d).~The sharpness of this transition is set by whether there exists a coalescence $\alpha_{n_c}^+ = \alpha_{n_c}^-$, with $\pm$ denoting the two solutions of Eq.~\eqref{Eq:ellipsoids:coherent} at $n_c$, at the precise position of the ring itself $n^*$ (see Supplementary Material~\ref{Sec:SM:displaced}).~For amplitude squeezing ($\varphi = \pi/2$), we find the coalescence $n_c = n^*$, with the two branches merging into the coherent offset exactly at the ATI peak, producing the sharp decrease of $\delta_{\text{nG}}$ observed in panel~(c). For phase squeezing ($\varphi = 0$), by contrast, the ATI peaks occur at $n^* = (I_p + \kappa^2\alpha_0^2/\omega^2 + \boldsymbol{p}^2/2)/\omega$, which is strictly greater than $n_c$ by an amount set by the offset contribution $\kappa^2\alpha_0^2/\omega^2$, and therefore the transition into the coherent-dominated regime is comparatively gradual, yielding the smoother decrease of $\delta_{\text{nG}}$ observed in panel (d).

\subsection{A quantum information perspective on the entangled ATI state: beyond heralding non-Gaussianity}
The strong non-Gaussian features of the ATI-heralded states also reflect a broader consequence of the ATI process:~the generation of entanglement between light and matter.~In this section, we explore a quantum information implication of this light-matter entanglement beyond the non-Gaussian state generation discussed above.

Following strong-field ionization, the joint light-matter system is generally described by~\cite{rivera-dean_erasing_2026}
\begin{equation}\label{Eq:joint:state}
	\ket{\Psi(\theta)}
		= \ket{\text{g}}\otimes \ket{\Phi(t_0)}
			+ \int \dd \boldsymbol{p} \ket{\boldsymbol{p}}\otimes \ket{\Phi(\boldsymbol{p},\theta)},
\end{equation}
with $\ket{\text{g}}$ denoting the initial state of the atom, and projection onto a specific $\ket{\boldsymbol{p}}$ yields the corresponding ATI-heralded states $\ket{\Phi(\boldsymbol{p})}$.~For notational convenience, we make explicit here the dependence of the state on the polarization mode $\theta$ to which squeezing is applied.~Thus, this state is generally entangled whenever the conditional optical states $\ket{\Phi(\boldsymbol{p})}$ associated with different photoelectron momenta are not mutually proportional, as is the case here for different values of $\theta$ [Fig.~\ref{Fig:GD:&:Fid}].~In fact, the consequences of the entanglement established between matter and light become more pronounced as the squeezing strength increases, opening up more ATI channels~[Fig.~\ref{Fig:Coeffs:&:PMDs}~(a)], that consequently result in a more mixed reduced electronic state upon tracing out the optical degrees of freedom, leading to progressively broader photoelectron probability distributions~[Fig.~\ref{Fig:Coeffs:&:PMDs}~(b)-(e)].~However, while many strong-field quantum optics analyses focus on the consequences of non-classical driving fields on the photoelectron momentum~\cite{stammer_colloquium_2025}, such measurements access only the electronic degrees of freedom, obtained by projecting Eq.~\eqref{Eq:joint:state} onto $\dyad{\boldsymbol{p}}$ and tracing over the optical field, yielding Eq.~\eqref{Eq:PMD}.~Such a measurement alone cannot therefore exhaust the full quantum information encoded in the joint light-matter state.

To quantify the information inaccessible to electron detection alone, we compare the Quantum Fisher Information (QFI) of the joint state in Eq.~\eqref{Eq:joint:state}, obtained as~\cite{helstrom_quantum_1969,fadel_quantum_2025}
\begin{equation}
	\text{QFI}
		= 4 \big[\!
					\braket{\partial_\theta \Psi(\theta)}
					- \abs{\braket{\Psi(\theta)}{\partial_{\theta}\Psi(\theta)}}^2
				\big],
\end{equation}
with the Classical Fisher Information (CFI) obtained from the photoelectron probability distribution $P(\boldsymbol{p}\vert\theta) =\tr[\lvert \braket{\boldsymbol{p}}{\Psi(\theta)}\rvert^2]$, given by~\cite{fisher_mathematical_1992,fadel_quantum_2025}
\begin{equation}
	\text{CFI}
		= \int \dd \boldsymbol{p}
				\dfrac{[\partial_\theta P(\boldsymbol{p}|\theta)]^2}{P(\boldsymbol{p}\vert \theta)},
\end{equation}
taking the driving field's squeezing polarization angle $\theta$ as the parameter of interest (see Supplementary Material~\ref{Sec:SM:QFI} for the closed-form expressions).~Under this choice, the CFI quantifies the information about $\theta$ accessible through the photoelectron probability distribution, while the QFI sets the maximum information about $\theta$ that can be extracted from the full quantum state, including its light-matter correlations.~In other words, the QFI is the maximal attainable information on the corresponding parameter over all possible measurements that can be done on the state.~Consequently, $\text{CFI}\leq \text{QFI}$, with equality only when the photoelectron measurement is optimal for estimating $\theta$~\cite{braunstein_statistical_1994,fadel_quantum_2025}.~Through the Cramér-Rao bound~\cite{helstrom_quantum_1969,braunstein_statistical_1994,fadel_quantum_2025}, this difference has direct consequences for the sensitivity of photoelectron momentum measurements relative to that achievable from the joint light-matter state,
\begin{equation}
	[\Delta\theta]^2
		\geq \dfrac{1}{N \ \text{CFI}}
		\geq \dfrac{1}{N\ \text{QFI}},  
\end{equation}
where $N$ denotes the number of independent repetitions on the same measurement.

\begin{figure}
	\centering
	\includegraphics[width=1\columnwidth]{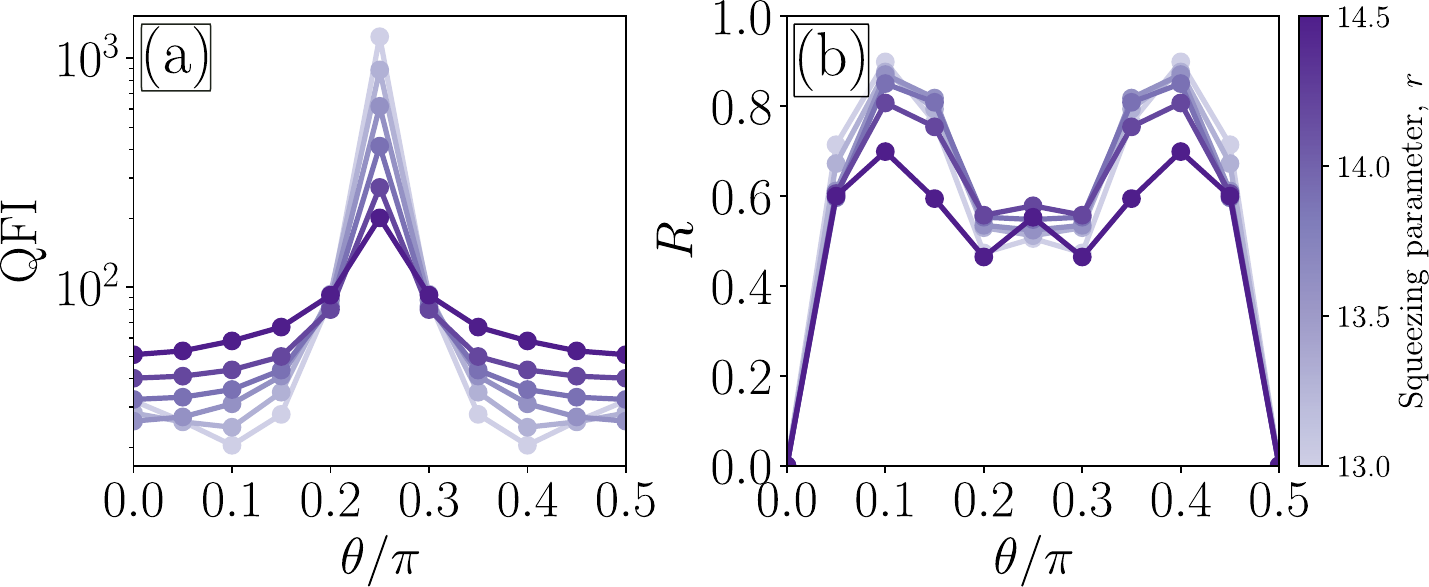}
	\caption{(a) Quantum Fisher Information as a function of the polarization angle $\theta$ of the mode to which squeezing is applied. (b) Ratio $R=\mathrm{CFI}/\mathrm{QFI}$ between the Classical and Quantum Fisher Information.~In all cases, $\omega=0.057$ a.u., $\kappa=10^{-8}$ a.u., and $I_p=0.5$ a.u., corresponding to hydrogen.}
	\label{Fig:QFI}
\end{figure}

Figure~\ref{Fig:QFI} displays these two information measures for various squeezing strengths when using BSV as driving fields, showing the QFI in panel~(a) and the information ratio $R = \text{CFI}/\text{QFI}$ in panel~(b).~At linear polarization ($\theta =0$ and $\theta=\pi/2$) the QFI remains finite, whereas the CFI vanishes identically ($R=0$) because the photoelectron probability distribution is symmetric under reversal of the ellipticity around this point, so that $\partial_\theta P(\boldsymbol{p}\vert \theta) = 0$.~Thus, although the PMD globally distinguishes linear from elliptical polarization, it is locally insensitive to small ellipticity variations of the squeezing polarization around the linear configuration, rendering local parameter estimation singular at $\theta = 0$ ($\theta = \pi/2$) when relying solely on the measured classical distribution of the emitted photoelectrons.~By contrast, measurements accessing the field degrees of freedom can exploit the quantum information retained in the joint state, with the quantum Cramér-Rao bound giving a single-shot precision bound, after ATI post-selection, of order $10^{-1}$ at $\theta = 0$ ($\theta = \pi/2$).~Away from this point, $R$ remains consistently below unity, reaching a maximum of $R\simeq 0.85$ near $\theta = 0.1\pi$ ($\varepsilon \simeq 0.1$).~Thus, the persistent gap between the CFI and the QFI demonstrates that photoelectron-only measurements generally capture only part of the quantum information stored in the joint light-matter state, highlighting the broader potential of ATI-generated light-matter entanglement beyond the generation of non-Gaussian states of light.

\section{DISCUSSION}
We conclude this work by summarizing its main findings and outlining some potential future perspectives.

\subsection{Summary}
In this work, we introduced the concept of ellipsoids in above-threshold ionization~[Fig.~\ref{Fig:Scheme}], arising as a natural extension of the semiclassical ATI rings~\cite{paulus_plateau_1994,lewenstein_rings_1995,becker_plateau_2018}. These emerge in quantum optical analyses where the electric field amplitude is treated as a quantized degree of freedom that can become correlated with the photoelectron through energy conservation.~From this perspective, a given semiclassical ATI ring is thus associated with multiple ellipsoids, each corresponding to a distinct ATI channel of different ponderomotive energy.~When driven by bright squeezed vacuum, various ATI channels can coherently contribute, with their number controlled by the squeezing strength~[Fig.~\ref{Fig:Coeffs:&:PMDs}], such that photoelectron heralding naturally generates optical states with strong non-Gaussian features~\cite{rivera-dean_erasing_2026} enabled by the extreme field strengths and photon numbers required to observe ATI.~We analytically characterized these states using a Gaussian bosonic encoding~\cite{centrone_gaussian_2026}, allowing us to obtain closed-form expressions for relevant quantum optical and quantum information measures.~Using this encoding, we identified the roles played by the light-matter coupling $\kappa$~[Fig.~\ref{Fig:G:matrix}] and the polarization of the squeezed mode~[Fig.~\ref{Fig:GD:&:Fid}] in shaping the properties and angular robustness of the heralded states, and to show how their non-Gaussian features and the momentum-space localization of relevant heralding regions can be further controlled through coherent displacements to the bright squeezed vacuum~[Fig.~\ref{Fig:Comp:Ph:to:Amp}].~Finally, we examined the information content of the full light-matter state~[Fig.~\ref{Fig:QFI}], finding that photoelectron-only measurements generally access only part of the information available in the joint state, highlighting light-matter entanglement as a broader resource for strong-field physics beyond non-Gaussian state generation.

\subsection{Outlook}
The generation of the high-photon-number ATI-heralded non-Gaussian states of light, while of particular interest for quantum information applications~\cite{rivera-dean_erasing_2026}, makes their characterization increasingly demanding as the degree of non-Gaussianity grows.~In fact, assuming ideal heralding, a tomographic reconstruction of the generated states using standard quantum optical measurements capable of resolving the phase-space interference fringes intrinsic to the considered coherent state superposition, requires a total number of measurement shots that scales as $\mathcal{O}([\omega/(\epsilon \kappa)^2])$, where $\epsilon$ denotes the relative statistical error in the measurements (see Supplementary Material~\ref{Sec:SM:Homodyne}).~For atomic systems, allowing for a statistical error of $10\%$, this corresponds to approximately $10^{14}-10^{15}$ measurements for a reasonably faithful resolution.~At a source repetition rate of 1 kHz~\cite{rasputnyi_high_2024,lemieux_photon_2025,tzur_measuring_2025,kern_single-shot_2026}, acquiring such statistics would require thousands to tens of thousands of years, even before accounting for the heralding probability, naturally motivating alternative approaches and platforms for enabling exact tomographic reconstruction of the heralded states. One possibility is to increase the coupling parameter $\kappa$, which reduces the phase-space separation between the coherent state components in the superposition and thereby the characterization overhead, while the non-Gaussinaity measure $\delta_{\text{nG}}$ remains significantly above unity even for $\kappa \sim 10^{-2}$ (see Supplementary Material~\ref{Subsec:SM:kappa}). Such an enhancement of $\kappa$ could be achieved by confined interaction regions such as through cavity-based configurations~\cite{yi_generation_2025} or the use of nanoscale systems~\cite{heimerl_multiphoton_2024,heimerl_driving_2025}, where estimates for $\kappa$ are on the order of $10^{-4}$ a.u. Given the $\kappa^{-2}$ scaling of the required statistics, this increase in coupling could susbstantially reduce the acquisition time needed for a faithful reconstruction of the heralded states.

Crucially, however, these estimates apply to the direct optical homodyne observation of the state itself, which demands standard measurements from quantum optics in a regime of extremely large photon numbers.~A compelling alternative is to characterize the state through physical processes that are naturally sensitive to this high-photon-number regime.~This motivates the emerging paradigm of strong-field tomography-like techniques, which seek extending established pump-probe attosecond methods~\cite{paul_observation_2001,hentschel_attosecond_2001,goulielmakis_direct_2004,pedatzur_attosecond_2015,park_direct_2018,liu_all-optical_2021}, originally developed to track ultrafast electron dynamics, toward the characterization of either non-classically driven strong-field outputs~\cite{tzur_measuring_2025,rivera-dean_attosecond_2026} or the non-classical driving fields themselves~\cite{stammer_attosecond_2026,dubois_quantum_2026,gholam-mirzaei_sub-cycle_2026,li_quantum_2026,ma_photoelectrons_2026,stammer_entanglement_2026}.~Such approaches offer a complementary route to probing the generated quantum states without requiring their direct tomographic reconstruction through conventional optical measurements.~Alternatively, one may seek to exploit the joint light-matter state directly, for instance by harnessing its properties for parameter estimation~\cite{maxwell_quantum_2021,NN_ellipsoids_draft}.

%TC:ignore
\section*{Acknowledgments}
J.~R.-D.~gratefully acknowledges Thomas Rook and Gurpahul Singh for fruitful and enjoyable discussions.

J.~R.-D. and C.~F.~M.~F.~acknowledge funding from UK Engineering and Physical Sciences Research Council (EPSRC) Funding, Grant UKRI2300 - Attosecond Photoelectron Imaging with Quantum Light (APIQuL).

ICFO-QOT group acknowledges support from:MCIN/AEI (PGC2018-0910.13039/501100011033,  CEX2019-000910-S/10.13039/501100011033, Plan National STAMEENA PID2022-139099NB, I00, project funded by MCIN/AEI/10.13039/501100011033 and by the ``European Union NextGenerationEU/PRTR'' (PRTR-C17.I1), FPI); Fundació Cellex; Fundació Mir-Puig; Generalitat de Catalunya (European Social Fund FEDER and CERCA program;Barcelona Supercomputing Center MareNostrum (FI-2023-3-0024); EU funding  (EU Horizon 2020 FET-OPEN QU-ATTO, 101168628, HORIZON-CL4-2022-QUANTUM-02-SGA  PASQuanS2.1.

M.K. acknowledges Royal Society funding under URF$\backslash$R1$\backslash$231460.

E.P. acknowledges Royal Society funding under URF$\backslash$R1$\backslash$211390.

\bibliography{References.bib}{}

\newpage
\clearpage

\appendix
\onecolumngrid
\begin{center}
	\textbf{\textsc{Supplementary Material}}
\end{center}

\section{ATI-heralded states in the limit of infinitely long driving fields}\label{Sec:SM:Deriv:State}
For the sake of generality, we consider ATI processes driven by bright squeezed vacuum (BSV) states occupying a mode with arbitrary polarization, i.e., when squeezing is applied along an arbitrarily polarized mode $\mu$.~Within the single-active-electron approximation, the initial state of the joint light-matter system can then be written as
\begin{equation}
	\ket{\Psi(t_0)}
		= \ket{\text{g}}
				\otimes \hat{S}_\mu(\Tilde{r})\ket{0},
\end{equation}
where $\hat{S}_\mu(\tilde{r}) = \exp[\tilde{r}(\hat{a}_\mu^{\dagger 2}-\hat{a}_\mu^{2})/2]$ is the squeezing operator acting on the polarization mode $\mu$, with $\hat{a}_\mu$ ($\hat{a}^\dagger_\mu$) denoting the annihilation (creation) operator acting on this mode.~Here, we omit higher harmonic orders of the driving field for clarity, as we are interested in ATI events, and take $\tilde{r}\in \mathbbm{R}$ which fixed the direction of the squeezed quadrature in phase-space, although the formalism can be straightforwardly extended to complex squeezing parameters $\tilde{r}\in \mathbbm{C}$. In the following, we first briefly introduce the description of the joint light-matter state at an arbitrary time $t\geq t_0$ following the strong-field dynamics leading to ATI, and then derive the main equations underlying the analysis presented in this work.~Atomic units are used throughout $(\hbar = \abs{\mathsf{e}} = m_{\mathsf{e}}=1)$, unless otherwise stated.

\subsection{Preliminaries: time-evolving the state}\label{Sec:SM:Preliminaries}
Given the single-quadrature expansion of BSV states, the initial state of the joint light-matter system can be expressed as
\begin{equation}
	\ket{\Psi(t_0)}
		= \int_{\mathbbm{R}} \dd \alpha \ \tilde{c}(\alpha;r)
				 \ket{\text{g}}\otimes \ket{\alpha},
\end{equation}
which we evolve according to the dynamics generated by the dipole-approximated Hamiltonian $\hat{H} = \hat{H}_{\text{at}} + \hat{\boldsymbol{r}}\cdot \hat{\boldsymbol{E}}(t)$, where $\hat{H}_{\text{at}}$ denotes the atomic Hamiltonian and the second term describes the light-matter interaction in the length gauge and in the interaction picture with respect to the field-free Hamiltonian.~The electric field operator is given by
\begin{equation}
	\hat{\boldsymbol{E}}(t)
		= -i\kappa \sum_\mu 
				\big[
					\hat{a}_\mu e^{-i\omega t}
					- \hat{a}^\dagger_\mu e^{i\omega t}
				\big].
\end{equation}

Denoting by $\hat{U}(t,t_0)$ the time-evolution operator generated by the Hamiltonian above, the joint light-matter state at any time $t\geq t_0$ can be written as
\begin{equation}
	\ket{\Psi(t)}
		= \hat{U}(t,t_0)\ket{\Psi(t_0)}
		= \int_{\mathbbm{R}}\dd\alpha\ \tilde{c}(\alpha;r)
				\hat{D}(\alpha)
					\hat{U}(t,t_0;\alpha)	
						\ket{\text{g}}\otimes \ket{0},
\end{equation}
where $\hat{U}(t,t_0;\alpha) = \hat{D}^\dagger(\alpha) \hat{U}(t,t_0)\hat{D}(\alpha)$ is a propagator in a displaced frame, satisfying the propagation equation
\begin{equation}
	i \pdv{\hat{U}(t;\alpha)}{t}
		= \Big[
				\hat{H}_{\text{at}}
				+ \hat{\boldsymbol{r}}
						\cdot
					\big(
						\hat{\boldsymbol{E}}(t)
						+ \boldsymbol{E}_{\text{cl}}(t;\alpha)
					\big)
			\Big]
			\hat{U}(t;\alpha),
\end{equation}
where $\boldsymbol{E}_{\text{cl}}(t;\alpha) = \mel{\alpha}{\hat{\boldsymbol{E}}(t)}{\alpha}$ is the classical field associated with the coherent state $\ket{\alpha}$. 

The above differential equation can be solved by expanding the propagator using Dyson expansions.~Restricting the dynamics to direct ATI by projecting the state onto momentum states with the relevant kinetic energy and neglecting vacuum-fluctuation contributions, Ref.~\cite{rivera-dean_erasing_2026} showed that within the strong-field approximation~\cite{lewenstein_theory_1994,lewenstein_rings_1995}, the quantum optical state associated with an electron with momentum $\boldsymbol{p}$ at time $t\geq t_0$ can be written as
\begin{equation}\label{Eq:SM:ATIh:state}
	\ket{\Phi(\boldsymbol{p},t)}
		= \braket{\boldsymbol{p}}{\Psi(t)}
		\simeq 
		-i \int_{\mathbbm{R}} \dd\alpha\ \tilde{c}(\alpha;r)
				\int^t_{t_0} \dd t' \ b(\boldsymbol{p},t';\alpha)\ket{\alpha},
\end{equation}
where $b(\boldsymbol{p},t';\alpha)$ denotes the ATI probability amplitude for ionization at time $t'$. More explicitly,
\begin{equation}\label{Eq:SM:ATI:prob:amp}
	b(\boldsymbol{p},t';\alpha)
		= \exp[-i \int^t_{t'} \dd \tau 
					\bigg\{
						\dfrac12 
							\Big[
								\boldsymbol{p}(\alpha)+\boldsymbol{A}_{\text{cl}}(\tau;\alpha)
							\Big]^2
						+ I_p
					\bigg\}]
				\boldsymbol{E}_{\text{cl}}(t';\alpha)
					\cdot
				\boldsymbol{d}
					\big(
						\boldsymbol{p}(\alpha) + \boldsymbol{A}_{\text{cl}}(t';\alpha)
					\big),
\end{equation}
where $\boldsymbol{p}(\alpha) = \boldsymbol{p} - \boldsymbol{A}_{\text{cl}}(t;\alpha)$, with $\boldsymbol{E}_{\text{cl}}(t;\alpha) = - \partial\boldsymbol{A}_{\text{cl}}(t;\alpha)/\partial t$.~In arriving to this expression, we have multiplied the whole expression by a global phase factor $I_p(t-t_0)$ to introduce $I_p$ inside the integral, to make similarities with semiclassical analyses~\cite{lewenstein_theory_1994,lewenstein_rings_1995} clearer.

\subsection{Derivation of the discrete coherent state superpositions}\label{Sec:SM:BSV:state}
In this subsection, we derive the main form of the state employed in the main text. To evaluate the ATI probability amplitudes analytically, we employ a local continuous wave approximation during the core interaction, while permitting the field envelope to adiabatically decay to zero in the asymptotic limits $t\to \pm \infty$, in the spirit of semiclassical analyses~\cite{lewenstein_rings_1995}. Under this assumption, we treat the amplitude as constant for the purpose of integration.~For the sake of generality, we focus on the case where the squeezing is applied to an arbitrary elliptically polarized mode, such that the vector potential reads in the linearly polarized basis as
\begin{equation}\label{Eq:SM:field:ellip}
	\boldsymbol{A}_{\text{cl}}(t;\alpha)
		= A(\alpha)
				\big[
					\boldsymbol{\epsilon}_\parallel
						\sin(\theta)\sin(\omega t)
					+ \boldsymbol{\epsilon}_{\perp}
						\cos(\theta)\cos(\omega t)
				\big]
		= A_{\parallel}(t;\alpha)
				\boldsymbol{\epsilon}_\parallel
			+ A_{\perp}(t;\alpha)
				\boldsymbol{\epsilon}_\perp,
\end{equation}
where $A(\alpha) = 2\kappa \alpha/\omega$.~In this expression, $\theta$ is an angle controlling the field's ellipticity, i.e., $\epsilon = 1-\lvert\cos[2](\theta)-\sin[2](\theta)\rvert$ (with $\epsilon=0$ for linear polarization and $\epsilon=1$ for circular), expressed in this way to ensure that for varying $\theta$ the field's intensity remains constant no matter the value of the ellipticity.

For this form of the vector potential, we find for the semiclassical action the following expression
\begin{equation}
	S(\boldsymbol{p},t,t';\alpha)
		= \int^{t}_{t'} \dd \tau
			\bigg\{
				\dfrac12 
					\Big[
						p_\parallel + A_{\parallel}(\tau;\alpha)
					\Big]^2
				+ \dfrac12 
					\Big[
						p_\perp + A_{\perp}(\tau;\alpha)
					\Big]^2
				+ I_p
		\bigg\}
	= S_{\parallel}(\boldsymbol{p},t,t';\alpha)
		+ S_{\perp}(\boldsymbol{p},t,t';\alpha)
		+ I_p(t-t'),
\end{equation}
where we have explicitly separated the action into the respective parallel and perpendicular components.~Solving each of the integrals explicitly, we arrive at
\begin{equation}
	\begin{aligned}
		S_{\parallel}(\boldsymbol{p},t,t';\alpha)
		&= \dfrac{p_{\parallel}^2}{2}(t-t')
			+ p_{\parallel}\sin(\theta)A(\alpha)
				\int^{t}_{t'} \dd\tau \sin(\omega \tau)
			+ \dfrac{A(\alpha)^2\sin[2](\theta)}{2}
				\int^{t}_{t'} \dd \tau \sin[2](\omega \tau) 
		\\
		&=	
		\bigg[
			\dfrac{p_{\parallel}^2}{2}
			+ \dfrac{A(\alpha)^2}{4} \sin[2](\theta)
		\bigg](t-t')
		-\dfrac{p_{\parallel}\sin(\theta)A(\alpha)}{\omega}
			\big[
				\cos(\omega t)
				- \cos(\omega t')
			\big]
		\\& \quad
		- \dfrac{A(\alpha)^2}{8\omega}\sin[2](\theta)
			\big[
				\sin(2\omega t)-\sin(2\omega t')
			\big],
	\end{aligned}
\end{equation}
\begin{equation}
	\begin{aligned}
		S_{\perp}(\boldsymbol{p},t,t';\alpha)
		&= \dfrac{p_{\perp}^2}{2}(t-t')
			+ p_{\perp}\cos(\theta)A(\alpha)
				\int^{t}_{t'} \dd\tau \cos(\omega \tau)
			+ \dfrac{A(\alpha)^2\cos[2](\theta)}{2}
				\int^{t}_{t'} \dd \tau \cos[2](\omega \tau) 
		\\
		&=	
		\bigg[
			\dfrac{p_{\perp}^2}{2}
			+ \dfrac{A(\alpha)^2}{4} \cos[2](\theta)
		\bigg](t-t')
		+ \dfrac{p_{\perp}\cos(\theta)A(\alpha)}{\omega}
			\big[\!
				\sin(\omega t)
				- \sin(\omega t')
			\big]
		\\&\quad	
		+ \dfrac{A(\alpha)^2}{8\omega}\cos[2](\theta)
			\big[\!
				\sin(2\omega t)-\sin(2\omega t')
			\big],
	\end{aligned}
\end{equation}
such that writing altogether, we finally arrive at
\begin{equation}
	S(\boldsymbol{p},t,t';\alpha)
	= \bigg[
			\dfrac{\boldsymbol{p}^2}{2}
			+ \dfrac{A(\alpha)^2}{4}
			+ I_p
		\bigg](t-t')
		+\phi(t;\alpha)
		- \phi(t';\alpha), 
\end{equation}
where we have denoted
\begin{equation}\label{Eq:phase:term}
	\begin{aligned}
		\phi(t;\alpha)
		&= \dfrac{A(\alpha)}{\omega}
		\big[
			p_{\perp}\cos(\theta)\sin(\omega t)
			- p_{\parallel}\sin(\theta)\cos(\omega t)
		\big]
		+ \dfrac{A(\alpha)^2}{8\omega}\sin(2\omega t)
			\big[\!
				1-2\sin[2](\theta)
			\big].
	\end{aligned}
\end{equation}

Introducing this inside Eq.~\eqref{Eq:SM:ATI:prob:amp}, we can then write
\begin{equation}
	b(\boldsymbol{p},t';\alpha)
		= \exp{-i\bigg[
						\dfrac{\boldsymbol{p}^2}{2}
						+ \dfrac{A(\alpha)^2}{4}
						+ I_p
					\bigg](t-t')-i\phi(t)}
			\underline{\boldsymbol{E}_{\text{cl}}(t';\alpha)
				\cdot
			\boldsymbol{d}
				\big(
					\boldsymbol{p}(\alpha)
					+ \boldsymbol{A}_{\text{cl}}(t';\alpha)
				\big)e^{i\phi(t';\alpha)}},
\end{equation}
where we note that the underlined term is a periodic function in $t'$ with period $T= 2\pi/\omega$.~We may therefore expand it in a Fourier series, i.e.,
\begin{equation}
	\boldsymbol{E}_{\text{cl}}(t';\alpha)
		\cdot
			\boldsymbol{d}
				\big(
					\boldsymbol{p}(\alpha)
					+ \boldsymbol{A}_{\text{cl}}(t';\alpha)
				\big)e^{i\phi(t';\alpha)}
	= \sum_{n=-\infty}^\infty
			B_n\big(\boldsymbol{p}(\alpha)\big) e^{-i n\omega t'},
\end{equation} 
with the Fourier coefficients $B_n(\cdot)$ given by
\begin{equation}\label{Eq:SM:def:Bn}
	B_n\big(\boldsymbol{p}(\alpha)\big)
		= \dfrac{1}{T}
			\int^T_0 \dd \tau\
				\boldsymbol{E}_{\text{cl}}(\tau;\alpha)
					\cdot
				\boldsymbol{d}
					\big(
						\boldsymbol{p}(\alpha)
						+ \boldsymbol{A}_{\text{cl}}(\tau;\alpha)
					\big)e^{i\phi(\tau;\alpha)+ in\omega \tau}.
\end{equation}
Substituting this expression inside Eq.~\eqref{Eq:SM:ATIh:state} we arrive, up to an irrelevant global phase, at
\begin{equation}
	\begin{aligned}
	\ket{\Phi(\boldsymbol{p},t)}
		&= \sum_{n=-\infty}^\infty
			\int_{\mathbbm{R}}
				\dd \alpha\ 
					\Tilde{c}(\alpha;r)
						\exp{-i\bigg[
							\dfrac{\boldsymbol{p}^2}{2}
							+ \dfrac{A(\alpha)^2}{4}
							+ I_p
							\bigg]t-i\phi(t)}
						B_n\big(\boldsymbol{p}(\alpha)\big)
						\\&\hspace{3cm}\times 
						\int^t_{t_0} \dd t'
							\exp{i\bigg[
								\dfrac{\boldsymbol{p}^2}{2}
								+ \dfrac{A(\alpha)^2}{4}
								+ I_p
								- n \omega
								\bigg]t'} \ket{\alpha}.
	\end{aligned}
\end{equation}

To proceed further, we introduce standard assumptions in the spirit of the semiclassical strong-field analyses~\cite{lewenstein_rings_1995}. As stated, we assume an infinitely long pulse to yield discrete ATI channels.~To fix the relative phases present in the state, we set the integration limits to $t = -t_0 = 2\pi N/\omega$, with $N\in \mathbbm{N}$.~Taking the limit $N\to\infty$, the time integral in the expression above can be approximated by a Dirac delta function, i.e.,
\begin{equation}\label{Eq:SM:Dirac:deltas}
	\begin{aligned}
		\ket{\Phi(\boldsymbol{p},t)}
			&= \sum_{n=-\infty}^\infty
				\int_{\mathbbm{R}}
					\dd \alpha\ 
						\Tilde{c}(\alpha;r)
						\exp{-i\bigg[
										\dfrac{\boldsymbol{p}^2}{2}
										+ \dfrac{A(\alpha)^2}{4}
										+ I_p
									\bigg]t-i\phi(t)}
						B_n\big(\boldsymbol{p}(\alpha)\big)
						\delta\bigg(
							\dfrac{\boldsymbol{p}^2}{2}
							+ \dfrac{A(\alpha)^2}{4}
							+ I_p
							- n \omega
						 \bigg)
						 \ket{\alpha},
	\end{aligned}
\end{equation}
up to normalization factors.~Note that this infinite-time idealization mathematically yields infinitely sharp ATI peaks; for a realistic finite pulse, the discrete coherent states would broaden into localized wavepackets in phase-space.~Taking into account that $\Tilde{c}(\alpha_n;r) = \Tilde{c}(-\alpha_n;r)$, and using the identity $\delta(g(x)) = \sum_i \delta(x-x_i)/|g'(x_i)|$ where $x_i$ represent the zeros of $g(x)$, the expression above can be written as
\begin{equation}
		\ket{\Phi(\boldsymbol{p},t)}
			= \sum_{n=n_c}^{\infty}
				\dfrac{1}{\abs{2\kappa^2 \alpha_n/\omega^2}}
					e^{-in \omega t - i\phi(t)}
					\Tilde{c}(\alpha_n;r)
				\Big[	
					B_n\big(\boldsymbol{p}(\alpha_n)\big)
					\ket{\alpha_n}
					+
					B_n\big(\boldsymbol{p}(-\alpha_n)\big)
					\ket{-\alpha_n}
				\Big],
\end{equation}
where the zeros of our function are given by
\begin{equation}\label{Eq:SM:alphan}
	\alpha_n 
		= \pm \dfrac{\omega}{\kappa}
			\sqrt{n\omega - I_p - \dfrac{\boldsymbol{p}^2}{2}},
\end{equation}
with the critical order $n_c$ obtained by imposing positivity of the radicand
\begin{equation}
	n_c
		= \Bigg\lceil
				\dfrac{1}{\omega}
				\bigg(
					I_p	
					+ \dfrac{\boldsymbol{p}^2}{2}
				\bigg)
			\Bigg\rceil.
\end{equation}
Thus, the condition in Eq.~\eqref{Eq:SM:alphan} corresponds to the ATI peaks but from a phase-space perspective:~ATI not only imposes a condition on the energy of the electron, but also a condition on the electric field amplitudes, such that $\alpha_n$ corresponds to the available ATI channels viewed in the quantum optical phase space.

\begin{figure}
	\centering
	\includegraphics[width=1\textwidth]{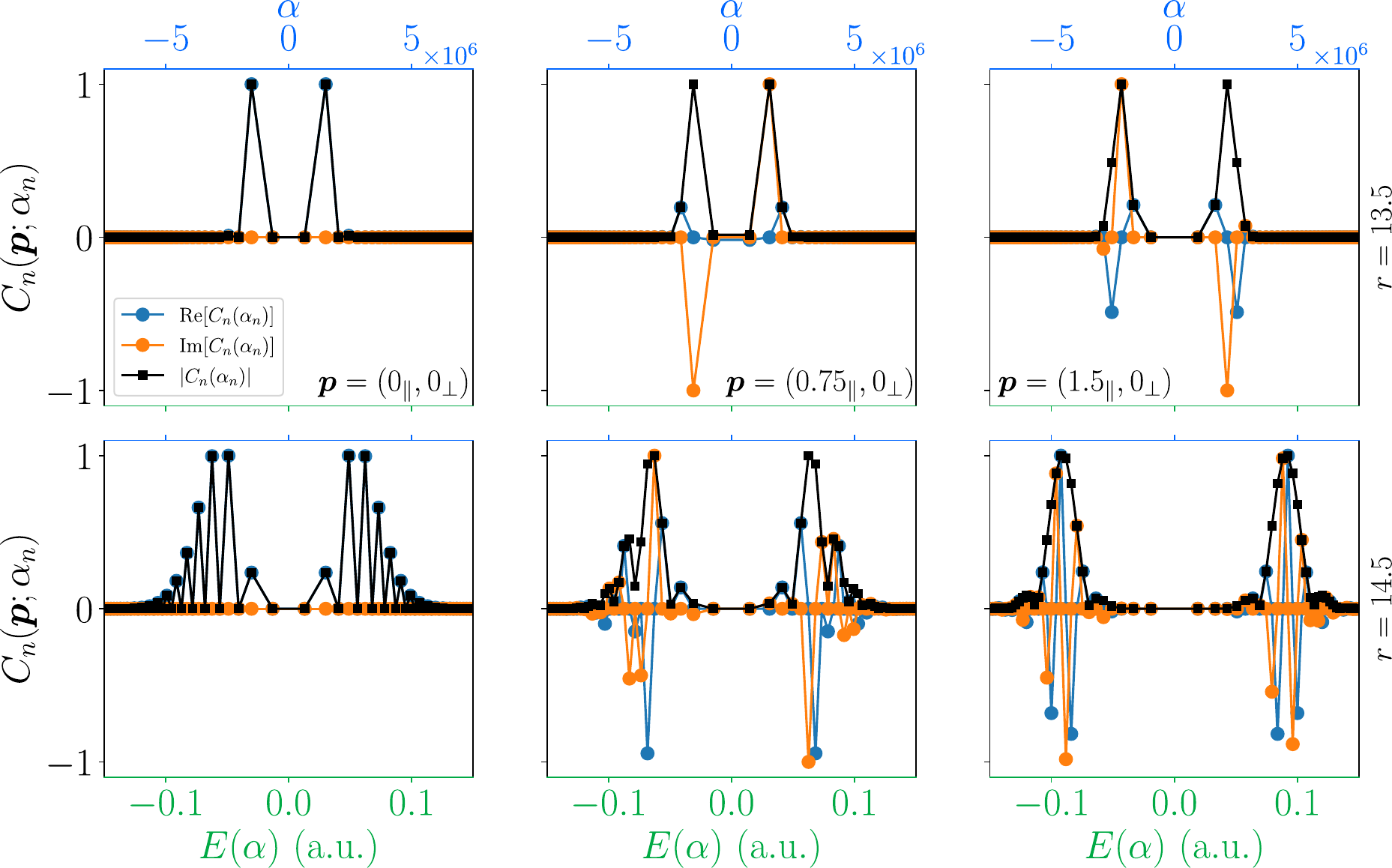}
	\caption{Coefficients $C_n(\boldsymbol{p};\alpha_n)$ obtained for a linearly polarized configuration along the $\parallel$-component ($\theta = \pi/2$ in Eq.~\eqref{Eq:SM:field:ellip}) for different squeezing parameters and momentum values.~The coefficients have been normalized to their maximum peak for visualization purposes.~In all plots, the upper axis (in blue) represents the coherent state amplitude $\alpha$, while the lower axis (in green) denotes the corresponding electric field amplitude, obtained as $E(\alpha) = 2 \kappa \alpha$.~Here, we use $\kappa = 10^{-8}$ a.u. and $\omega = 0.057$ a.u.}
	\label{Fig:SM:Cn}
\end{figure}

With this mapping established, we now link the canonical momentum $\boldsymbol{p}$ to the kinetic momentum measured at the detector.~To do this, we explicitly apply our adiabatic turn-off assumption a posteriori.~As $t\to\infty$, the field envelope slowly vanishes $(\boldsymbol{A}(t)\to0)$, ensuring that the canonical and kinetic momentum asymptotically coincide, so that $\boldsymbol{p}(\alpha) = \boldsymbol{p}$.~Under this adiabatic condition, the asymptotic Volkov phase $\phi(t)$ strictly vanishes, and we finally arrive at
\begin{equation}\label{Eq:SM:final:state}
	\begin{aligned}
	\ket{\Phi(\boldsymbol{p})}
	&= \sum_{n=n_c}^{\infty}
		\dfrac{\Tilde{c}(\alpha_n;r)}{\abs{2\kappa^2 \alpha_n/\omega^2}}
		\Big[	
			B_n(\boldsymbol{p};\alpha_n)
				\ket{\alpha_n}
			+
			B_n(\boldsymbol{p};-\alpha_n)
				\ket{-\alpha_n}
		\Big]
	\\
	&\equiv
		\sum_{n=n_c}^{\infty}
			\Big[
				C_n(\boldsymbol{p};\alpha_n)
					\ket{\alpha_n}
				+ C_n(\boldsymbol{p};-\alpha_n)
					\ket{-\alpha_n}
			\Big], 
	\ \text{with}\ \
		C_n(\boldsymbol{p};\alpha_n) 
			=
				\dfrac{\Tilde{c}(\alpha_n;r)}{\abs{2\kappa^2 \alpha_n/\omega^2}}
				 B_n(\boldsymbol{p};\alpha_n),
	\end{aligned}
\end{equation}
which corresponds to the coherent state superposition presented in the main text.~For illustration purposes, Fig.~\ref{Fig:SM:Cn} displays the coefficients $C_n(\boldsymbol{p};\alpha_n)$ for two values of the squeezing strength and several momentum values, for a linearly polarized driver along the $\parallel$-component ($\theta = \pi/2$ in Eq.~\eqref{Eq:SM:field:ellip}).~As can be observed, the larger the squeezing strength, the more ATI channels are allowed, consequently determining the number of coherent states in the superposition. Furthermore, due to the nature of our driving field, which is centered around the phase-space origin and therefore has vanishing electric field expectation values, the modulus of the coefficients is symmetric around the origin, whereas their phase is generally not.~In fact, noting that a change of $\alpha \to -\alpha$ in Eq.~\eqref{Eq:SM:def:Bn} is equivalent to switching $t \to t + \pi/\omega$, one finds that
\begin{equation}\label{Eq:SM:rel:B:pos:neg}
	B_n(\boldsymbol{p};-\alpha)
		= B_n(\boldsymbol{p};\alpha) e^{i n\pi},
\end{equation}
which explicitly accounts for the phase difference on either side of $\alpha = 0$ in Fig.~\ref{Fig:SM:Cn}.~A special configuration corresponds to $\boldsymbol{p} = \boldsymbol{0}$, for which there is no electron momentum offset.In this case, ionization happens at exactly every half-cycle of the field, thereby leading to destructive interference of the odd orders, provided that $\boldsymbol{E}_{\text{cl}}(t;\alpha)\cdot \boldsymbol{d}(\boldsymbol{p}+\boldsymbol{A}_{\text{cl}}(t;\alpha)) = \boldsymbol{E}_{\text{cl}}(t;-\alpha)\cdot \boldsymbol{d}(\boldsymbol{p}+\boldsymbol{A}_{\text{cl}}(t;-\alpha))$.

\subsection{Recovering the photoelectron probability distributions}
The photoelectron probability distributions (PMDs) denote the probability of measuring the electron with a given momentum $\boldsymbol{p}$ and, as such, they are computed as
\begin{equation}
	P(\boldsymbol{p})
		= \lim_{\substack{t\to\infty \\ t_0\to-\infty}}
			\abs{\braket{\boldsymbol{p}}{\Psi(t)}}^2
		= \braket{\Phi(\boldsymbol{p})},
\end{equation}
that is, as the norm of the quantum optical state presented in Eq.~\eqref{Eq:SM:final:state}. Working out the expression, one therefore arrives at
\begin{equation}
	P(\boldsymbol{p})
		= \sum_{n=n_c}^\infty
				\sum_{m=n_c}^\infty
					\Big[
						C_n(\boldsymbol{p};\alpha_n)
							C^*_m(\boldsymbol{p};\alpha_m)
								\braket{\alpha_m}{\alpha_n}
                        +C_n(\boldsymbol{p};-\alpha_n)
							C^*_m(\boldsymbol{p};-\alpha_m)
								\braket{-\alpha_m}{-\alpha_n}
					\Big].
\end{equation}
Under typical atomic excitation conditions, one has $\kappa = 10^{-8}$, meaning that from Eq.~\eqref{Eq:SM:alphan}, the difference between two consecutive coherent states scales as $\abs{\alpha_{n+1}-\alpha_n} = \mathcal{O}(\kappa^{-1})$.~Given that $\braket{\alpha_m}{\alpha_n} = \exp[-(\alpha_m - \alpha_n)^2/2]$, the overlap between two consecutive coherent states is therefore on the order of $\text{exp}[-2 \times 10^{10}]$.~Thus, up to corrections of order $\mathcal{O}(\text{exp}(-c/\kappa^{2}))$, one can approximate the expression above as
\begin{equation}
	P(\boldsymbol{p})
		\simeq \sum_{n=n_c}^\infty
					\abs{C_n(\boldsymbol{p};\alpha_n)}^2,
\end{equation}
which in turn corresponds to the expression for PMDs obtained using the so-called ``small single-photon amplitude''~\cite{gorlach_high-harmonic_2023} or sometimes also referred to as ``classical''~\cite{rivera-dean_structured_2025} limits, under the local continuous wave approximation. Here, however, one can clearly see the reason why the limit behaves well: in the context of strong-field physics processes, the relevant dynamics occur at macroscopically large distances in phase-space, involving on the order of $10^{16}$ photons of distance, and therefore the corresponding coherent states have negligible overlap.~In Sec.~\ref{Subsec:SM:kappa} of this Supplementary Material, we analyze the consequences increasing values of $\kappa$ have on our state. 

\begin{figure}[h!]
	\centering
	\includegraphics[width=1\textwidth]{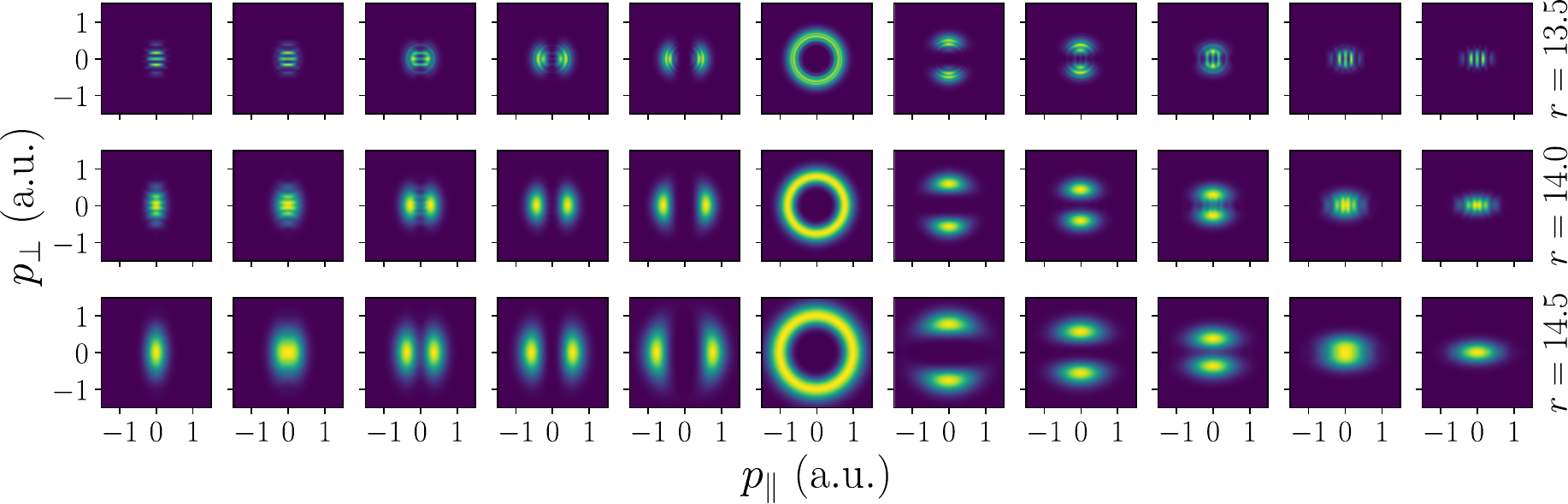}
	\caption{Photoelectron probability distributions obtained for various squeezing strengths (different rows) when squeezing is applied along different polarization modes, ranging from linear along the $\perp$-component (leftmost plots, $\theta = 0$), through perfectly circularly polarized (central plot, $\theta = \pi/4$) to linear polarization along the $\parallel$-component (rightmost plots, $\theta = \pi/2$. Here, we use $\kappa = 10^{-8}$ a.u. and $\omega = 0.057$ a.u.}
	\label{Fig:SM:PMDs}
\end{figure}

Figure~\ref{Fig:SM:PMDs} displays PMDs for various squeezing strengths and field ellipticities, ranging from linear along the $\perp$-component (leftmost plots, $\theta = 0$), through perfect circular polarization (central plot, $\theta = \pi/4$), to linear polarization along the $\parallel$-component (rightmost plots, $\theta = \pi/2$).~As observed, for the smallest value of the squeezing strength, corresponding to the upper row in Fig.~\ref{Fig:SM:Cn}, only few ATI channels are excited, and consequently the obtained PMDs display some characteristic ring features that follow the polarization mode of the field.~As $r$ increases, more ATI channels are allowed and contribute  incoherently to the total probability, washing out the characteristic interference features.

\subsection{ATI-heralded states under the presence of a coherent offset}\label{Sec:SM:displaced}
Let us consider now the case where the driving field is a displaced squeezed state, such that the initial state of the joint light-matter system reads
\begin{equation}
	\ket{\Psi(t_0)}
		= \int_{\mathbbm{R}} \dd\alpha\ \Tilde{c}(\alpha;r)
				\ket{\text{g}}\otimes \hat{D}(\alpha_0 e^{i\varphi})\ket{\alpha},
\end{equation}
where $\alpha_0 \geq 0$ is the initial phase-space displacement of the BSV state, and $\varphi$ indicates the quadrature along which this displacement takes place such that setting $\varphi=0$ ($\varphi = \pi/2$) yields a phase-squeezed (amplitude-squeezed).~At any time $t\geq t_0$, the joint light-matter state can be written as
\begin{equation}
	\ket{\Psi(t)}
		= \hat{U}(t,t_0)\ket{\Psi(t_0)}
		= \int_{\mathbbm{R}} \dd \alpha\ \Tilde{c}(\alpha;r)
				\hat{D}(\alpha_0e^{i\varphi})
					\hat{D}(\alpha)
						\hat{U}(t,t_0;\alpha,\alpha_0) \ket{\text{g}}\otimes \ket{0},
\end{equation}
where $\hat{U}(t,t_0;\alpha) = \hat{D}^\dagger(\alpha) \hat{D}^\dagger(\alpha_0e^{i\varphi}) \hat{U}(t,t_0)\hat{D}(\alpha_0e^{i\varphi})\hat{D}(\alpha)$ satisfies the propagation equation
\begin{equation}
	i \pdv{\hat{U}(t;\alpha,\alpha_0)}{t}
		= \Big[
				\hat{H}_{\text{at}}
				+ \hat{\boldsymbol{r}}
					\cdot
					\big(
						\hat{\boldsymbol{E}}(t) + \hat{\boldsymbol{E}}_{\text{cl}}(t;\alpha) +   \hat{\boldsymbol{E}}_{\text{cl}}(t;\alpha_0,\varphi)
					\big)
			\Big]\hat{U}(t;\alpha,\alpha_0),
\end{equation}
with $\hat{\boldsymbol{E}}_{\text{cl}}(t;\alpha_0,\varphi) = \langle \alpha_0e^{i\varphi}\vert \hat{\boldsymbol{E}}(t)\vert \alpha_0e^{i\varphi}\rangle$ the classical field associated with the coherent state $\ket{\alpha_0e^{i\varphi}}$.~We therefore see that the analysis for the displaced scenario is equivalent to the one described in Secs.~\ref{Sec:SM:Preliminaries} and \ref{Sec:SM:BSV:state}, upon the substitution $\boldsymbol{A}_{\text{cl}}(t;\alpha) \to \boldsymbol{A}_{\text{cl}}(t;\alpha,\alpha_0,\varphi) \equiv \boldsymbol{A}_{\text{cl}}(t;\alpha)+\boldsymbol{A}_{\text{cl}}(t;\alpha_0,\varphi)$ (and equivalently for the electric field), which explicitly reads as
\begin{equation}
	\begin{aligned}
	\boldsymbol{A}_{\text{cl}}(t;\alpha,\alpha_0,\varphi)
		&= \Big\{\!
				\big[
					A(\alpha_0) \cos(\varphi) + A(\alpha)
				\big]\sin(\omega t)
				+ A(\alpha_0)\sin(\varphi)\cos(\omega t)
			\!\Big\}
				\sin(\theta)\boldsymbol{\epsilon}_{\parallel}
			\\&\quad
			+ \Big\{\!
				\big[
					A(\alpha_0) \cos(\varphi) + A(\alpha)
				\big]\cos(\omega t)
				- A(\alpha_0)\sin(\varphi)\sin(\omega t)
			\!\Big\}\cos(\theta)\boldsymbol{\epsilon}_{\perp}.
	\end{aligned}
\end{equation}

Following the same analysis as in Sec.~\ref{Sec:SM:BSV:state}, we can express the semiclassical action as
\begin{equation}
	S(\boldsymbol{p},t,t';\alpha,\alpha_0,\varphi)
		= 
			\bigg[
				\dfrac{\boldsymbol{p}^2}{2}
				+ \dfrac{[A(\alpha_0)\cos(\varphi)+A(\alpha)]^2}{4}
				+ \dfrac{[A(\alpha_0)\sin(\varphi)]^2}{4}
				+ I_p
			\bigg](t-t')
			+ \phi(t;\alpha,\alpha_0,\varphi)
			- \phi(t';\alpha,\alpha_0,\varphi),
\end{equation}
where $\phi(t;\alpha,\alpha_0,\varphi)$ is given by
\begin{equation}
	\begin{aligned}
	\phi(t;\alpha,\alpha_0,\varphi)
		&= \dfrac{A(\alpha_0)\cos(\varphi) + A(\alpha)}{\omega}
				\big[
					p_{\perp} \cos(\theta)\sin(\omega t)
					- p_{\parallel} \sin(\theta)\cos(\omega t)
				\big]
			\\&\quad
			+ \dfrac{A(\alpha_0)\sin(\varphi)}{\omega}
				\big[
					p_{\perp}\cos(\theta)\cos(\omega t)
					+ p_{\parallel}\sin(\theta)\sin(\omega t)
				\big]
			+ \dfrac{[A(\alpha_0)\cos(\varphi)+A(\alpha)]^2}{8\omega}
				\big[
					1-2\sin[2](\theta)
				\big]\sin(2\omega t)
			\\&\quad
			+ \dfrac{A(\alpha_0)\sin(\varphi)}{8\omega}
				\big[
					1-2\cos[2](\theta)
				\big]\sin(2\omega t)
			+ \dfrac{[A(\alpha_0)\cos(\varphi)+A(\alpha)]A(\alpha_0)\sin(\varphi)}{4\omega}
				\big[
					1-2\sin[2](\theta)
				\big]\cos(2\omega t),
	\end{aligned}
\end{equation}
which results in the following ATI-heralded states
\begin{equation}\label{Eq:SM:Dirac:deltas:displaced}
	\begin{aligned}
		\ket{\Phi(\boldsymbol{p},t)}
			&= 	\hat{D}(\alpha_0e^{i\varphi})
			\sum_{n=-\infty}^\infty
				\int_{\mathbbm{R}}
				\dd \alpha\ 
					\Tilde{c}(\alpha;r)
					\exp{-i\bigg[
						\dfrac{\boldsymbol{p}^2}{2}
						+ \dfrac{[A(\alpha_0)\cos(\varphi)+A(\alpha)]^2}{4}
						+ \dfrac{[A(\alpha_0)\sin(\varphi)]^2}{4}
						+ I_p
			\bigg]t-i\phi(t)}
			\\& \hspace{4cm}\times
			B_n(\boldsymbol{p})
			\delta\bigg(
				\dfrac{\boldsymbol{p}^2}{2}
				+ \dfrac{[A(\alpha_0)\cos(\varphi)+A(\alpha)]^2}{4}
				+ \dfrac{[A(\alpha_0)\sin(\varphi)]^2}{4}
				+ I_p
				- n \omega
			\bigg)
	\ket{\alpha},
	\end{aligned}
\end{equation}
and that sets the following condition for the $\alpha$ terms in the superposition
\begin{equation}\label{Eq:SM:displaced:condition}
	\alpha_n 
		= - \alpha_0 \cos(\varphi)
			\pm \dfrac{\omega}{\kappa}
			\sqrt{n\omega -I_p -\dfrac{\boldsymbol{p}^2}{2} - \dfrac{\kappa^2 \alpha_0^2 \sin[2](\varphi)}{\omega^2}},
\end{equation}
for $n \geq n_c$, with
\begin{equation}
	n_c 
		=\bigg\lceil 
				\dfrac{1}{\omega}
				\bigg(
					I_p + \dfrac{\boldsymbol{p}^2}{2}
					+ \dfrac{\kappa^2 \alpha_0^2 \sin[2](\varphi)}{\omega^2}
				\bigg)
			\bigg\rceil.
\end{equation}

It is worth noting that, for amplitude squeezing $(\varphi = \pi/2)$, at the precise location of the ATI rings generated by the coherent displacement alone, i.e., in the absence of squeezing, one has
\begin{equation}
	\dfrac{1}{\omega}
		\bigg(
			I_p + \dfrac{\boldsymbol{p}_{\text{sc}}^2}{2}
			+ \dfrac{\kappa^2 \alpha_0^2 \sin[2](\varphi)}{\omega^2}
		\bigg) \in \mathbbm{W},
\end{equation}
such that $\alpha_{n_c} = 0$.~Thus, as $\boldsymbol{p}_{\text{sc}}$ the two solutions $\pm \alpha_{n_c}$ coalesce and, at the coalescence point, the coefficient of the corresponding components diverges, since the derivative of the argument of the Dirac delta vanishes ($g'(\alpha_{n_c}) = 0$). This divergence is a consequence of the infinitely long pulse approximation: for finite pulses, these ATI peaks broaden because time-reversal symmetry is not fully satisfied along the entire pulse.~To avoid problems with the divergence, in the evaluation of quantities related to amplitude squeezing we assume a finite but long pulse.

This is not a problem for phase squeezing $(\varphi = 0)$, where $\abs{g'(\alpha_n)} \propto \abs{\alpha_n + \alpha_0}$.~In this case, the semiclassical ATI peaks are located at 
\begin{equation}
	n^* = \dfrac{1}{\omega}
				\bigg(
					I_p
					+ \dfrac{\boldsymbol{p}^2}{2}
					+ \dfrac{A(\alpha_0)^2}{4}
				\bigg) > n_c,
\end{equation}
at which $\alpha_{n^*} = 0$ and  $\alpha_{n^*} = -2\alpha_0$, both giving $\abs{g'(\alpha_{n^*})} = \alpha_0$.~We note that equality can occur when $\alpha_0 = 0$ (BSV scenario), yet this does not correspond to an ATI event since the probability of finding an photoelectron at that electric field amplitude is zero.

\section{Properties of the ATI heralded states}

\subsection{Brief detour on Gaussian superpositions for bosonic encodings}\label{Sec:SM:Bos:Enc}
In this section, we briefly summarized the framework of Gaussian superpositions for bosonic encodings used here, and introduced in Ref.~\cite{centrone_gaussian_2026}.~The central idea is that a bosonic state belonging to the span of a finite set of linearly independent, generally non-orthogonal Gaussian states, $\mathcal{B}_D = \{\ket{g}_k\}_{k=0}^{D-1} \subset \mathcal{H}$ can be represented exactly within an effective $D$-dimensional Hilbert space.~This provides an alternative to Fock-basis representations requiring a truncation of the infinite-dimensional Hilbert space.~Such framework is particularly well suited to our problem because the states considered in Eq.~\eqref{Eq:SM:final:state} are superpositions of coherent states, and therefore belong to the class of Gaussian superpositions considered in Ref.~\cite{centrone_gaussian_2026}. Moreover, for realistic light-matter coupling parameters ($\kappa \sim 10^{-8}$ a.u.), a Fock-basis treatment is numerically impractical, since each coherent state can contain a very large number of photons, with $\alpha \propto \omega/\kappa \simeq 5.7 \times 10^{6}$.

Importantly, although every element of $\mathcal{B}_D$ is Gaussian, a generic state in $\text{Span}(\mathcal{B}_D)$ need not to be Gaussian. Moreover, the states in $\mathcal{B}_D$ are generally non-orthogonal, with their overlaps defining the Gram matrix $G_{j,k} := \braket{g_j}{g_k}$ which, since the states $\ket{g_k}$ are linearly independent, is Hermitian and positive definite. Representing the elements of $\mathcal{B}_D$ as the row vector
\begin{equation}
	\varPsi = 
		\begin{bmatrix}
			\ket{g_0} & \cdots & \ket{g_{D-1}}
		\end{bmatrix},
\end{equation}
an orthonormal basis for $\text{Span}(\mathcal{B}_D)$ can be constructed as
\begin{equation}
	\varPhi = \varPsi G^{-1/2}
				=
					\begin{bmatrix}
						\ket{s_0} & \cdots & \ket{s_{D-1}}
					\end{bmatrix},
\end{equation}
with $\varPhi^\dagger \varPhi = \mathbbm{1}_D$ by definition, where the orthonormal states $\ket{s_k}$ are, in general, non-Gaussian states.~Therefore, any state $\ket{\Psi}\in\text{Span}(\mathcal{B}_D)$ can be written as
\begin{equation}\label{Eq:SM:state:orthonormal}
	\ket{\Phi}
		= \sum_{k=0}^{D-1} c_k \ket{g_k}
		= \varPsi \mathsf{c}
		= \varPhi G^{1/2} \mathsf{c},
\end{equation}
where $\mathsf{c} = [c_0 \cdots c_{D-1}]^T$ with $c_k \in \mathbbm{C}$.~Thus, once the finite set $\mathcal{B}_D$ and the Gram matrix $G$ are known, states in $\text{Span}(\mathcal{B}_D)$ can be mapped onto an equivalent $D$-dimensional representation, allowing the relevant quantum information quantities to be evaluated using finite-dimensional linear algebra.

In our case, $\mathcal{B}_D$ is constructed from a finite subset of the coherent states appearing in Eq.~\eqref{Eq:SM:alphan}. Since $n\in \mathbbm{Z}$, the complete set of such coherent states is infinite. For a given physical state, however, the expansion can be truncated at sufficiently large $n$, owing to its finite mean photon number, and here we choose $n_{\text{cutoff}} = 100$, for which the results are well converged for the squeezing parameters considered in the main text.~The corresponding truncated states is then represented by a finite set of coherent states, whose amplitudes determine the coefficients $c_k$ in Eq.~\eqref{Eq:SM:state:orthonormal}.~Then, taking into account the two roots in Eq.~\eqref{Eq:SM:alphan}, the resulting dimension is $D = 2(n_{\text{cutoff}}-n_c)$.

\begin{figure}[h!]
	\centering 
	\includegraphics[width=1\textwidth]{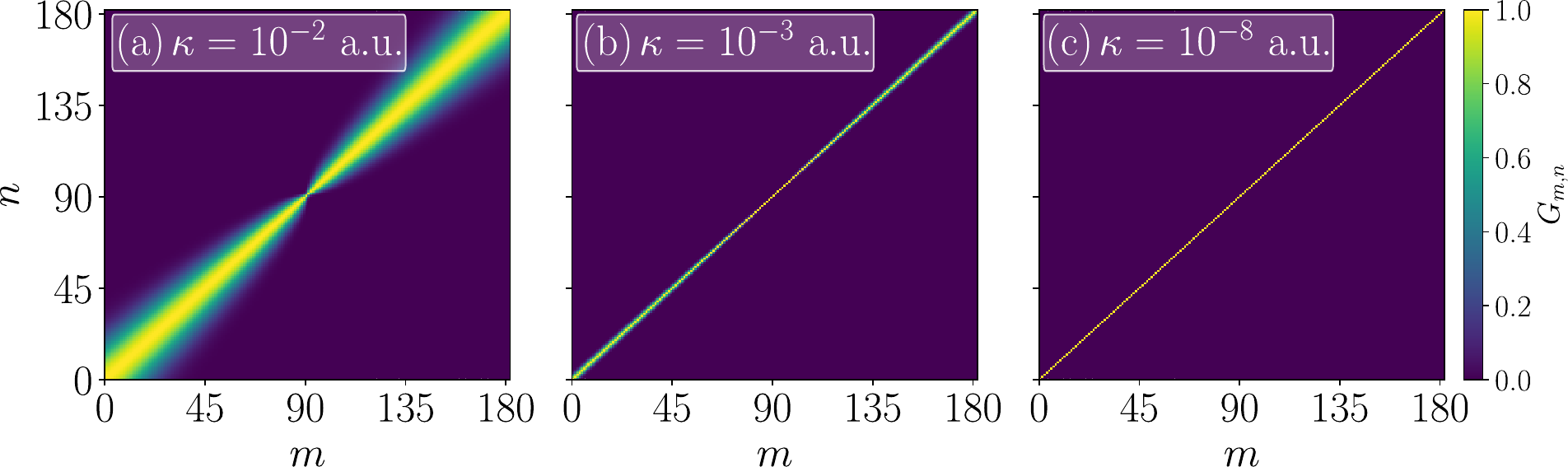}
	\caption{Gram matrix obtained for various values of $\kappa$. The states in the set $\mathcal{B}_D$ have been ordered such that the two extremes correspond to $-\alpha_{n_\text{cutoff}}$ and $+\alpha_{n_\text{cutoff}}$, respectively, with the coherent state amplitudes arranged in increasing order between them. Here, we have set $\omega = 0.057$ a.u., $\boldsymbol{p} = \boldsymbol{0}$ a.u., and $I_p = 0.5$, corresponding to Hydrogen atoms.}
	\label{Fig:SM:Gram:matrix}
\end{figure}

The structure of the Gram matrix is determined by the overlaps between the coherent states and is therefore strongly controlled by $\kappa$ and $n$, which sets the separation between the coherent state amplitudes.~Figure~\ref{Fig:SM:Gram:matrix} shows the Gram matrix for $\boldsymbol{p} = \boldsymbol{0}$ and three values of $\kappa$.~The states in $\mathcal{B}_D$ are ordered such that the two extremes correspond to $-\alpha_{n_\text{cutoff}}$ and $+\alpha_{n_\text{cutoff}}$, respectively, with the coherent state amplitudes arranged in increasing order between them.~With this ordering, $G$ is symmetric about its center and, as observed, the matrix exhibits a pronounced diagonal structure.~Around the center, corresponding to the largest separation between states associated with the two branches of Eq.~\eqref{Eq:SM:alphan} (when $n_c$), the off-diagonal overlaps are strongly suppressed, while moving towards the edges, the coherent states become closer and the diagonal structure broadens.~This broadening depends strongly on $\kappa$: it is particularly evident for $\kappa = 10^{-2}$ a.u~[panel (a)] and becomes progressively weaker as $\kappa$ decreases [panel (b), $\kappa = 10^{-3}$ a.u.], eventually approaching $G= \mathbbm{1}_D$ when $\kappa$ is sufficiently small [panel (c), $\kappa = 10^{-8}$ a.u.].

The behavior follows directly from the separation between consecutive coherent state amplitudes, which we can exactly write as
\begin{equation}
	\abs{\alpha_{n+1}-\alpha_n}
		= \dfrac{\omega^3}{\kappa^2 (\alpha_{n+1}+\alpha_n)}
        = \dfrac{\omega^2}{\kappa \big[\sqrt{(n+1)\omega - I_p - \boldsymbol{p}^2/2}+\sqrt{n\omega - I_p - \boldsymbol{p}^2/2}\big]}.
\end{equation}
Therefore, the separation between consecutive coherent states scales as $\kappa^{-1}n^{-1/2}$, and hence, increasing $\kappa$ or $n$ brings neighboring coherent states closer together, increasing their overlap and broadening the Gram matrix away from the diagonal.~Conversely, for sufficiently small $\kappa$, the coherent states become nearly orthogonal and $G$ approaches the identitiy matrix.

\subsection{Non-Gaussian distance}\label{Sec:SM:GD}
The states presented in Eq.~\eqref{Eq:SM:ATIh:state} are expressed as discrete superposition of coherent states with different amplitudes and, in general, therefore constitute non-Gaussian states.~Moreover, since they are pure non-Gaussian states, their Wigner function representation necessarily exhibit negative regions~\cite{hudson_when_1974}.~However, due to their large photon numbers, non-Gaussianity measures based on direct phase-space inspection, such as the Wigner negative volume~\cite{walschaers_non-gaussian_2021}, are computationally expensive to evaluate (see Sec.~\ref{Subsec:SM:kappa} for a detailed discussion). In this context, the non-Gaussian distance, i.e., the distance of a given state $\hat{\rho}$ from the set of Gaussian states, provides a natural and computationally tractable measure of non-Gaussianity in the present system. Such a distance is defined as~\cite{genoni_quantifying_2008}
\begin{equation}
	\delta_{\text{nG}}(\hat{\rho})
		= S\big(\hat{\rho}\vert\!\vert \tau(\hat\rho)\big)
		= S\big(\tau(\hat{\rho})\big)
			- S(\hat{\rho}),
\end{equation}
that is, as the relative entropy distance between $\hat{\rho}$ and the reference Gaussian state $\tau(\hat{\rho})$ having the same first and second-order moments as $\hat{\rho}$.~Here $S(\cdot)$ denotes the von Neumann entropy of the corresponding states~\cite{NielsenBookCh1}.~For the Gaussian reference state $\tau(\hat{\rho})$, this entropy can be written as~\cite{centrone_gaussian_2026}
\begin{equation}
	S\big(\tau(\hat{\rho})\big)
		= \bigg(
				\nu + \dfrac12
			\bigg)
			\log(\nu + \dfrac12)
			-
			\bigg(
				\nu - \dfrac12
			\bigg)
			\log(\nu - \dfrac12),
\end{equation}
where $\nu$ denotes the symplectic eigenvalues of the covariance matrix of $\hat{\rho}$, which we denote by $\Gamma$. In the single-mode case, this reduces to $\nu = \sqrt{\det(\Gamma)}$.~Since $\hat{\rho}$ in our case corresponds to the pure state in Eq.~\eqref{Eq:SM:ATIh:state}, we have $S(\hat{\rho}) = 0$, and the evaluation of $\delta_{\text{nG}}$ therefore reduces to computing the covariance matrix of the state. 

Defining the quadrature operators as $\hat{X}_1 = (\hat{a}+\hat{a}^\dagger)/\sqrt{2}$ and $\hat{X}_2 = (\hat{a}^\dagger-\hat{a})/(i\sqrt{2})$, we find for the first-order moments
\begin{align}
	&\langle \hat{X}_1\rangle
		= \dfrac{1}{\mathcal{N}\sqrt{2}}
				\sum_{n,m}
					C_n C^*_m
					(\alpha_n + \alpha_m)
					\braket{\alpha_m}{\alpha_n}
					\simeq
						\dfrac{\sqrt{2}}{\mathcal{N}}\sum_n \abs{C_n}^2 \alpha_n,
	\\&
	\langle \hat{X}_2\rangle
		= \dfrac{1}{\mathcal{N}\sqrt{2}}
			\sum_{n,m}
				C_n C^*_m
				(\alpha_n - \alpha_m)
				\braket{\alpha_m}{\alpha_n}
				\simeq 0,
\end{align}
where the last equality holds in the regime $\kappa = 10^{-8}$ a.u., for which the Gram matrix of the state is effectively diagonal [Fig.~\ref{Fig:SM:Gram:matrix}~(c)].~Within this regime, the normalization constant simply reads $\mathcal{N} = \sum_n \abs{C_n}^2$ where, for simplicity, we omit the $(\boldsymbol{p};\alpha_n)$ dependence of $C_n$ in these expressions.~In Sec.~\ref{Subsec:SM:kappa}, we discuss the consequences of increasing $\kappa$ for the non-Gaussian distance. For the second-order moments, we instead find
\begin{align}
	&\langle \hat{X}_1^2\rangle
		= \dfrac{1}{2\mathcal{N}} 
			\sum_{n,m}
				C_n C^*_m
				\big(
					\alpha_n^2 + 2\alpha_n \alpha_m + \alpha_m^2 +1
				\big)
				\braket{\alpha_m}{\alpha_n}
		\simeq
			\dfrac{1}{2\mathcal{N}}
				\sum_n \abs{C_n}^2
					\big(
						4\alpha_n^2 + 1
					\big),
	\\&
	\langle \hat{X}_2^2\rangle
		= -\dfrac{1}{2\mathcal{N}} 
			\sum_{n,m}
				C_n C^*_m
				\big(
					\alpha_n^2 - 2\alpha_n \alpha_m + \alpha_m^2 -1
				\big)
					\braket{\alpha_m}{\alpha_n}
		\simeq
			\dfrac{1}{2},
	\\& \langle \hat{X}_2\hat{X}_1 \rangle
		= \dfrac{i}{2\mathcal{N}}
				\sum_{n,m}
					C_n C^*_m
					\big(
						\alpha_n^2 - \alpha_m^2 + 1
					\big)
					\braket{\alpha_m}{\alpha_n}
		\simeq \dfrac{i}{2},
\end{align}
such that the covariance matrix explicitly reads
\begin{equation}
	\Gamma 
		= 
		\begin{pmatrix}
			\dfrac{1}{2\mathcal{N}}
				\sum_n \abs{C_n}^2 
					\big(
						4\alpha_n^2 + 1
					\big)
					 - \dfrac{2}{\mathcal{N}^2} 
					 \big(
					 	\sum_n \abs{C_n}^2\alpha_n
					 \big)^2 & 0 \\
				0 & \dfrac12
		\end{pmatrix}.
\end{equation}

\begin{figure}
	\centering
	\includegraphics[width=1\textwidth]{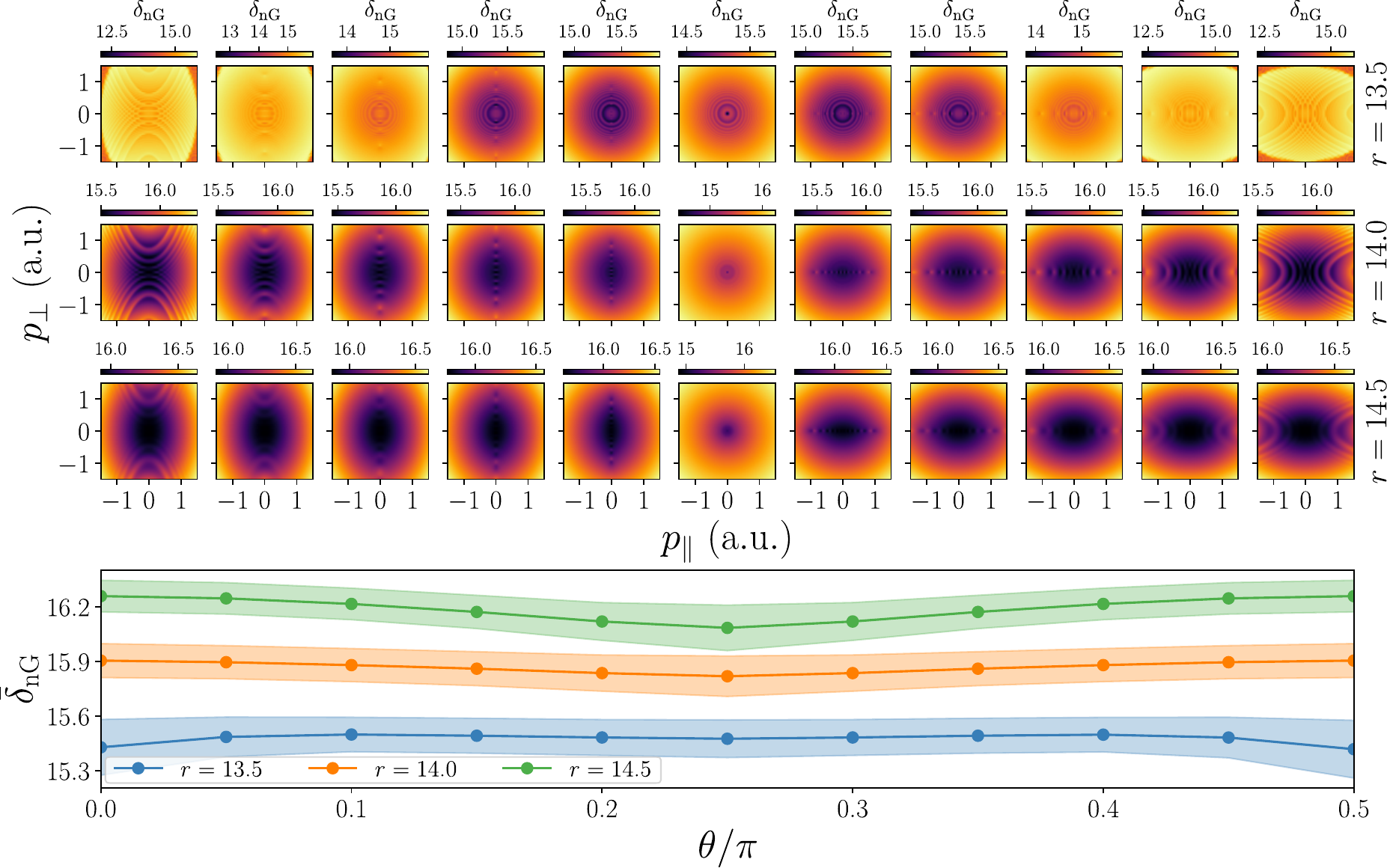}
	\caption{Non-Gaussian distance obtained for various squeezing strengths (different rows in the upper part of the figure and different curves in the lower part) when squeezing is applied along different polarization modes, ranging from linear polarization along the $\perp$-component (leftmost plots, $\theta = 0$), through perfect circular polarization (central plots, $\theta = \pi/4$), to linear polarization along the $\parallel$-component (rightmost plots, $\theta = \pi/2$).~The upper part displays the non-Gaussian distance as a function of $\boldsymbol{p}$, while the lower part displays the mean (solid curve) and standard deviation (shaded region) of the corresponding distributions. Here, we use $\kappa = 10^{-8}$ a.u. and $\omega = 0.057$ a.u.}
	\label{Fig:SM:GDs}
\end{figure}

The upper part of Fig.~\ref{Fig:SM:GDs} displays the Gaussian distance as a function of $\boldsymbol{p}$ for three different squeezing strengths and the same field configurations as those shown in Fig.~\ref{Fig:SM:PMDs}, ranging from linear along the $\perp$-component (leftmost plots, $\theta = 0$), through perfect circular polarization (central plot, $\theta = \pi/4$), to linear polarization along the $\parallel$-component (rightmost plots, $\theta = \pi/2$).~Similarly to the PMDs, increasing values of $r$ leads to progressively broader and less sharply defined momentum dependencies. Furthermore, as shown in the lower part of Fig.~\ref{Fig:SM:GDs}, which displays the mean (solid line) and standard deviation (shaded region) of the $\delta_{\text{nG}}$ distributions shown above, the non-Gaussian distances increases with $r$. This is expected, since increasing $r$ opens up more ATI channels and therefore increases the number of coherent states in the superposition, as illustrated in Fig.~\ref{Fig:SM:Cn}.

\subsection{Fidelity of the states along ATI rings}\label{Sec:SM:Fidelity}
\begin{figure}[h!]
	\centering
	\includegraphics[width=0.9\textwidth]{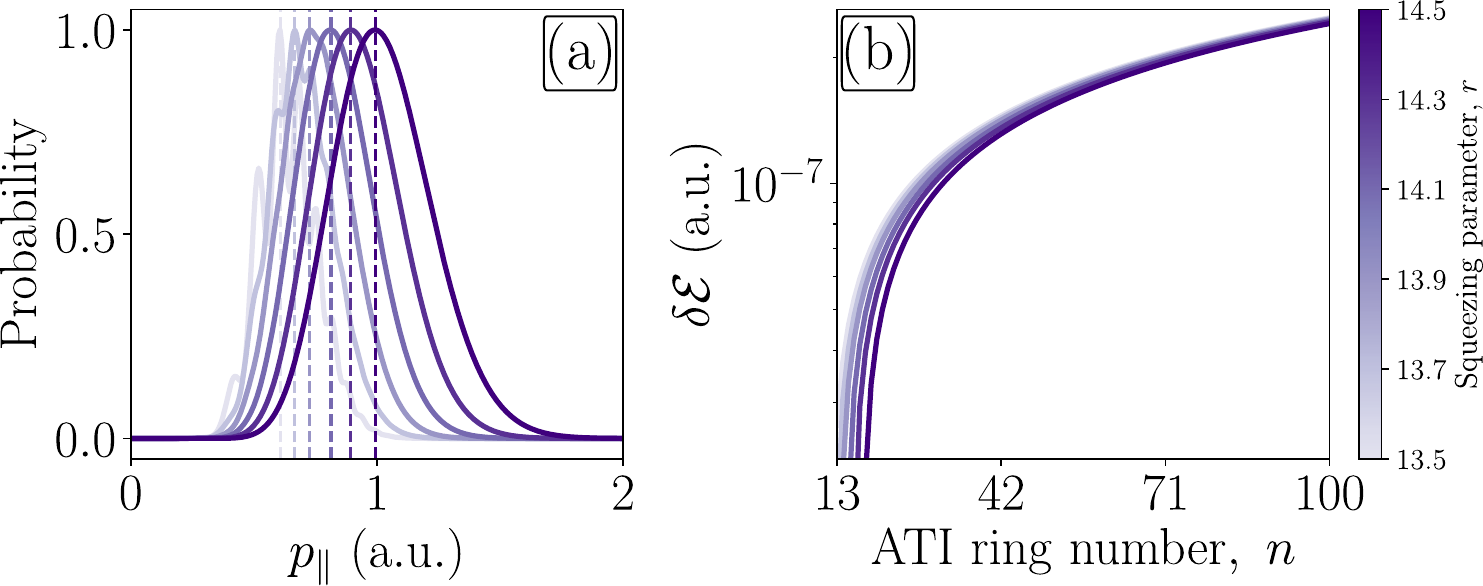}
	\caption{(a) Cut of the PMD, normalized to its maximum value, along the $p_{\perp}=0$ axis for different squeezing strengths when squeezing is applied along a circularly polarized mode.~The dashed lines indicate the values of $p_{\parallel}$ at which the PMD reaches its maximum.~(b) Maximum tolerable fluctuation in the photoelectron energy for maintaining a fidelity of 90\% between the coherent states $\ket{\alpha_n(\boldsymbol{p})}$ and  $\ket{\alpha_n(\boldsymbol{p}+\delta\boldsymbol{p})}$.~For each squeezing strength, $\boldsymbol{p}$ is fixed to the momentum corresponding to the maximum identified in panel (a).~Here, $\kappa = 10^{-8}$ a.u. and $\omega_L = 0.057$ a.u.}
	\label{Fig:SM:Prob:Fid:radius}
\end{figure}

In Fig.~\ref{Fig:GD:&:Fid}~(b) and (c) of the main text, we evaluate the fidelity of the generated states along a given ATI ring, i.e., we fix the photoelectron energy by parametrizing the momentum as $\boldsymbol{p}(\varphi) = (p_0 \cos(\varphi), p_0 \sin(\varphi))$, where $p_0$ determines the radius of the ATI ring.~We then compute the fidelity of the ATI-heralded states as a function of the azimuthal angle $\varphi$,
\begin{equation}
	\mathcal{F}(\varphi)
		= \dfrac{\abs{\braket{\Phi(\boldsymbol{p}(0))}{\Phi(\boldsymbol{p}(\varphi))}}^2}{\braket{\Phi(\boldsymbol{p}(0))}\braket{\Phi(\boldsymbol{p}(\varphi))}}.
\end{equation}
We perform this analysis for both a circularly polarized mode [panel (b)] and a linearly polarized mode [panel (a)], although the procedure used to determine $p_0$ differs between the two cases:
\begin{itemize}
	\item \textbf{Circular polarized mode.}~For circular polarization, the PMD exhibits a a ring-like structure [Fig.~\ref{Fig:SM:PMDs}] with interference patterns whose visibility depends on the squeezing parameter $r$.~For each value of $r$ considered, we first identify the value of $p_0$ at which the ATI probability is maximum, indicated by the dashed vertical lines in Fig.~\ref{Fig:SM:Prob:Fid:radius}~(a).~Since this maximum occurs at a finite value of $p_0$, which increases with increasing $r$, we then evaluate the fidelity as a function of $\varphi$ at the corresponding value of $p_0$.
	
	\item \textbf{Linear polarized mode.}~For linear polarization, the above procedure cannot be applied.~In this case, increasing $r$ progressively washes out the characteristic interference structure of the PMD, which instead approaches a Gaussian-like distribution with its maximum at $\boldsymbol{p}=\boldsymbol{0}$.~We therefore fix $p_0=0.5$ a.u., well within the direct ATI regime and different from zero, for all values of $r$ considered and evaluate the fidelity as a function of $\varphi$ along the corresponding circle in momentum space.
\end{itemize}

The analysis above allows us to assess the robustness of the generated states against a finite angular resolution in the photoelectron heralding measurement. In particular, for a fixed photoelectron energy, varying the emission angle $\varphi$ leaves the coherent state amplitudes in the discrete sum of Eq.~\eqref{Eq:SM:ATIh:state} unchanged, since they depend only on the photoelectron energy, thus the variation of fidelity along the ring therefore originates from the change of the coefficients $C_n(\boldsymbol{p};\alpha_n)$ with $\varphi$.~A different source of experimental uncertainty is the finite energy resolution of the photoelectron measurement which, in contrast to angular uncertainty, directly modifies the coherent state amplitudes.~We therefore characterize the sensitivity of the generated state to an energy fluctuation $\delta \mathcal{E}$ by considering the fidelity between two coherent states with amplitudes $\alpha_n(\mathcal{E})$ and $\alpha_n(\mathcal{E} + \delta\mathcal{E})$ which, for sufficiently small $\delta \mathcal{E}$, their fidelity can be expanded in terms of the Quantum Fisher Information (QFI) as~\cite{meyer_fisher_2021}
\begin{equation}
	\mathcal{F}(\delta \mathcal{E})
		= 1 - \dfrac{\delta \mathcal{E}^2}{4}\text{QFI}(\mathcal{E}),
\end{equation}
where $\text{QFI}(\mathcal{E})$ is the QFI associated with the parameter $\mathcal{E}$ (see Sec.~\ref{Sec:SM:QFI} for a more detailed explanation).~For a pure state, it is given by
\begin{equation}
	\text{QFI}(\mathcal{E})
		= 4
			\Big[\!
				\braket{\partial_{\mathcal{E}} \alpha_n}
				- \abs{\braket{\alpha_n}{\partial_{\mathcal{E}} \alpha_n}}^2
			\Big].
\end{equation} 
Requiring the fidelity to remain within a small amount $\epsilon$ of unity, i.e., $F \geq 1-\epsilon$, gives the maximum tolerable energy uncertainty
\begin{equation}\label{Eq:SM:perb:fidelity}
	\delta \varepsilon
		= \dfrac{2\sqrt{\epsilon}}{\sqrt{\text{QFI}(\mathcal{E})}}.
\end{equation}

\begin{figure}[h!]
	\centering
	\includegraphics[width=1\textwidth]{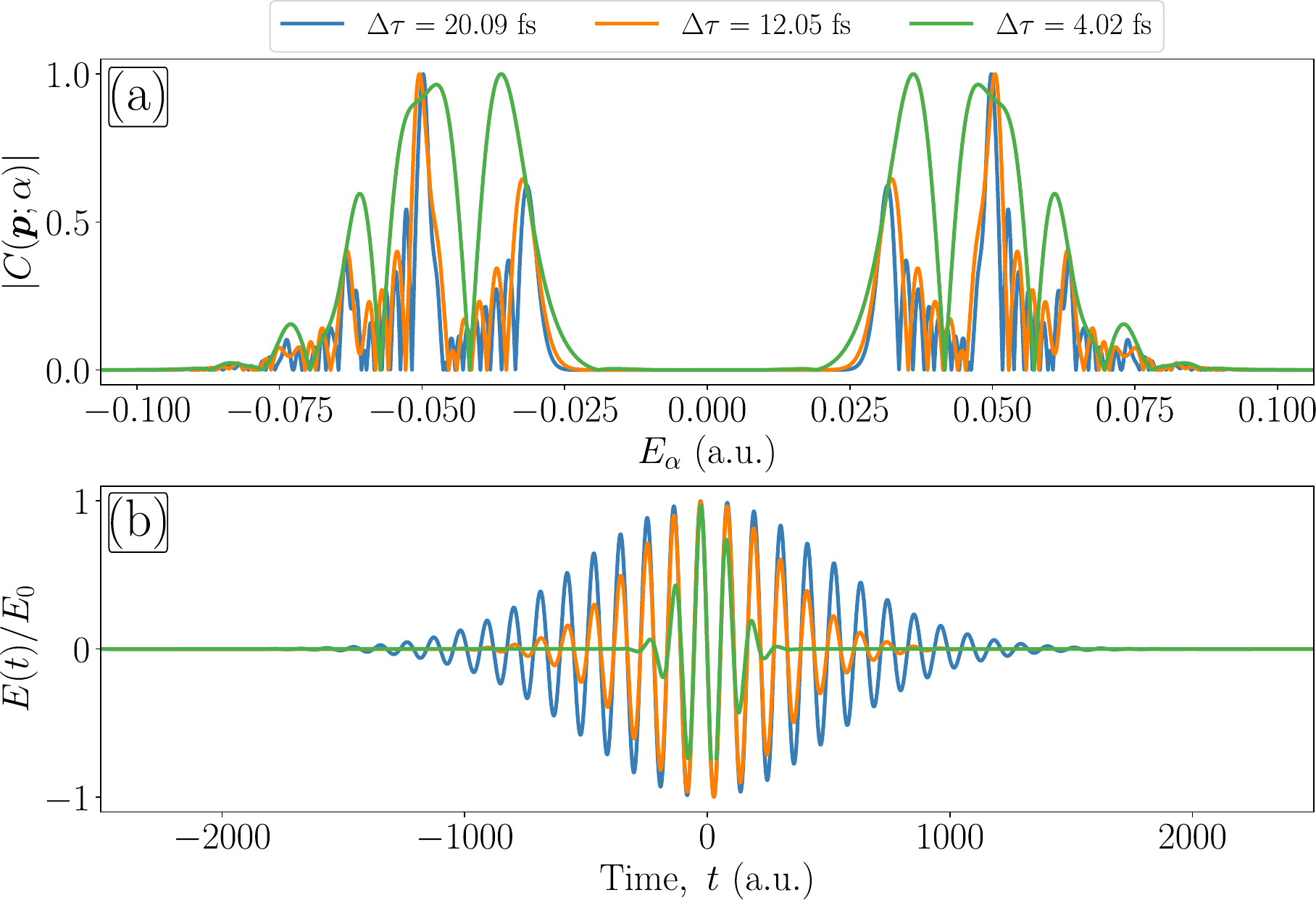}
	\caption{Panel (a) displays the pulses used to compute the coefficients $C(\boldsymbol{p};\alpha)$ shown in panel (b), where the $x$-axis in the latter represents the electric field strength $E_{\alpha} = 2\kappa \alpha$.~For ease of representation, we use $\kappa = 10^{-6}$ and $r = 9$, which yield field intensities comparable to those obtained for $\kappa = 10^{-8}$ and $r \simeq 14.1$, with $\omega_L = 0.057$ a.u.}
	\label{Fig:SM:Coefficients:pulse}
\end{figure}

In our case, the coherent state amplitudes have a fixed phase, and hence $\ket{\partial_{\mathcal{E}} \alpha_n}$
\begin{equation}
	\ket{\partial_{\mathcal{E}} \alpha_n}
		= \partial_{\mathcal{E}}
			\big[
				\hat{D}(\alpha_n)
			\big] \ket{0}
		= \pdv{\alpha_n}{\mathcal{E}}
		\hat{D}(\alpha_n)\ket{1}
		= \dfrac{\omega}{2\kappa}
				\big[ 
					n\omega - I_p - \mathcal{E}
				\big]^{-\frac12}
				\hat{D}(\alpha_n)\ket{1},
\end{equation}
such that the $\text{QFI}(\mathcal{E})$ reads
\begin{equation}
	\text{QFI}(\mathcal{E})
		= 4 \bigg(
					\pdv{\alpha_n}{\mathcal{E}}
				\bigg)^2
		= \bigg(
				\dfrac{\omega}{\kappa}
			\bigg)^2
			\big[
				n\omega - I_p - \mathcal{E}
			\big]^{-1},
\end{equation}
which substituted into Eq.~\eqref{Eq:SM:perb:fidelity} yields
\begin{equation}
	\delta \mathcal{E}
		= \dfrac{2\kappa\sqrt{\epsilon}}{\omega}
			\big[
				n\omega - I_p - \mathcal{E}
			\big]^{1/2}.
\end{equation}
This result shows that the required resolution scales as $\kappa/\omega$ which, for $\kappa = 10^{-8}$ a.u.~and $\omega_L = 0.057$ a.u., imposing a fidelity reduction of no more than $10\%$ gives $\delta \mathcal{E} \sim 10^{-7}$ a.u.~for the momentum values highlighted in Fig.~\ref{Fig:SM:Prob:Fid:radius}~(a), as shown in panel (b).~This resolution is substantially below typical experimental energy resolutions, which are of order $10^{-3}-10^{-4}$ a.u.~at best~\cite{dura_ionization_2013}, making this source of noise a plausible mechanism for reducing the pure state nature of the heralded states.~Indeed, assuming that $C_n(\boldsymbol{p};\alpha_n)$ varies negligibly over the corresponding momentum interval, an energy fluctuation of this magnitude leads to $\abs{\braket{\Phi(\boldsymbol{p})}{\Phi(\boldsymbol{p}+\delta\boldsymbol{p})}}^2 \simeq 1- \epsilon$.~We note that, for the $\delta \varepsilon$ considered found above, the overlap between neighboring coherent states remains negligible, $\braket{\alpha_{n+1}(\boldsymbol{p})}{\alpha_{n}(\boldsymbol{p}+\delta \boldsymbol{p}} \simeq 0$  as such modifications would be equivalent to $\delta \mathcal{E} = \omega_L\sim10^{-2}$ a.u.~It is important to note, however, that this stringent energy resolution is a consequence of the infinitely long pulse limit, under which the state in Eq.~\eqref{Eq:SM:final:state} is represented as a discrete sum of coherent states.~For finite pulses, su as those considered in Fig.~\ref{Fig:SM:Coefficients:pulse}~(a), the expansion becomes quasi-continuous.~Indeed, as the pulse duration decreases [Fig.~\ref{Fig:SM:Coefficients:pulse}~(b)], the discrete peaks shown in Fig.~\ref{Fig:SM:Cn} broaden, thereby increasing the energy interval over which the generated states remain indistinguishable.~Consequently, finite pulse durations relax the stringent energy-resolution requirement obtained in the monochromatic limit.

\subsection{Quantum and Classical Fisher Information}\label{Sec:SM:QFI}
We begin this section by defining the quantum and classical Fisher information, deriving their expressions in terms of the unnormalized state and probability distribution used to compute them, respectively.~We then derive the specific expressions needed to evaluate both quantities in our analysis.

\subsubsection{Definition and evaluation for unnormalized states}
For a one-dimensional parameter $\theta$, the Quantum Fisher Information is formally defined as~\cite{meyer_fisher_2021}
\begin{equation}\label{Eq:SM:QFI:1D}
	\text{QFI}(\theta)
	= 4
		\big[
			\!\braket{\partial_\theta \psi(\theta)}
			- \abs{\braket{\partial\psi(\theta)}{\psi(\theta)}}^2
		\big].
\end{equation}
Let us denote as $\relaxket{\tilde{\psi}(\theta)}$ the unnormalized version of the state.~In what follows, we proceed to evaluate the QFI for this version of the state, as it provides a complete expression that does not require to evaluate derivatives of the $\theta$-dependent normalization parameter.~Given that $\ket{\psi(\theta)} = \relaxket{\tilde{\psi}(\theta)}/\sqrt{N(\theta)}$ with $N(\theta) = \langle \tilde{\psi}(\theta)\vert \tilde{\psi}(\theta)\rangle$ the normalization constant, we find for its derivative
\begin{equation}
	\ket{\partial_\theta \psi(\theta)}
		= - \dfrac12 N(\theta)^{-3/2} \dot{N}(\theta) \relaxket{\tilde{\psi}(\theta)}
			+ N(\theta)^{-1/2}\relaxket{\partial_{\theta}\tilde{\psi}(\theta)},
		\ \text{with} \
	\dot{N}(\theta) 
		= \langle \tilde{\psi}(\theta)\vert \partial_\theta \tilde{\psi}(\theta)\rangle
			+ \langle \partial_{\theta} \tilde{\psi}(\theta)\vert \tilde{\psi}(\theta)\rangle.
\end{equation}
Then, for the first term in Eq.~\eqref{Eq:SM:QFI:1D} we find
\begin{equation}
	\begin{aligned}
		\langle \partial_{\theta}\psi(\theta)\vert \partial_\theta \psi(\theta)\rangle
		&= \dfrac14 N(\theta)^{-3}\dot{N}(\theta)^2 
				\langle \tilde{\psi}(\theta)\vert \tilde{\psi}(\theta)\rangle
					+ N(\theta)^{-1}
				\langle 
				\partial_{\theta}\tilde{\psi}(\theta)
				\vert 
					\partial_\theta \tilde{\psi}(\theta)
				\rangle
			\\&\quad 
				-\dfrac{1}{2}N(\theta)^{-2}\dot{N}(\theta)
				\big[
					\langle \tilde{\psi}(\theta)\vert \partial_\theta \tilde{\psi}(\theta)\rangle
					+ \langle \partial_{\theta} \tilde{\psi}(\theta)\vert \tilde{\psi}(\theta)\rangle
				\big]
		\\&= N(\theta)^{-1}
			\langle 
				\partial_{\theta}\tilde{\psi}(\theta)
				\vert 
				\partial_\theta \tilde{\psi}(\theta)
			\rangle
			-
			\dfrac14 N(\theta)^{-2}\dot{N}(\theta)^2,
	\end{aligned}
\end{equation}
while the second term yields
\begin{equation}
	\begin{aligned}
		\abs{\langle \partial_{\theta}\psi(\theta)\vert \psi(\theta)\rangle}^2
		&= \abs{-\dfrac{1}{2}N(\theta)^{-1} \dot{N}(\theta)
			+ N(\theta)^{-1} 
			\langle \partial_{\theta}\tilde{\psi}(\theta)\vert \tilde{\psi}(\theta)\rangle}^2
		\\
		&= -\dfrac{1}{4}N(\theta)^{-2} \dot{N}(\theta)^2
			+ N(\theta)^{-2} 
			\big\lvert\!\langle \partial_{\theta}\tilde{\psi}(\theta)\vert \tilde{\psi}(\theta)\rangle\big\rvert^2.
	\end{aligned}
\end{equation}
Thus, combining both expression we find that the QFI can be rewritten for the unnormalized version of the state as
\begin{equation}\label{Eq:SM:QFI:1D:unnorm}
	\text{QFI}(\theta)
	= 4\Bigg[
			\dfrac{\langle 
				\partial_{\theta}\tilde{\psi}(\theta)
				\vert 
					\partial_\theta \tilde{\psi}(\theta)
				\rangle}{N(\theta)}
			- \dfrac{\big\lvert\!\langle \partial_{\theta}\tilde{\psi}(\theta)\vert \tilde{\psi}(\theta)\rangle\big\rvert^2}{N(\theta)^2}
		\Bigg].
\end{equation}

From these expressions, either Eq.~\eqref{Eq:SM:QFI:1D} or \eqref{Eq:SM:QFI:1D:unnorm}, we can see that the QFI for a 1D parameter space corresponds to the variance of a Hermitian symmetrized version of the operator $\partial_\theta$, which is usually referred to as symmetric logarithmic derivative $\hat{L}_{\theta}$~\cite{meyer_fisher_2021}, defined through
\begin{equation}
	\partial_{\theta}\hat{\rho}
		= \frac12
			\Big[
				\hat{L}_{\theta}\hat{\rho} + \hat{\rho}\hat{L}_\theta
			\Big],
\end{equation}
and which encodes how the state changes as a function of the parameter $\theta$.~By construction, $\hat{L}_{\theta}$ determines the optimal measurement for a fixed family of states $\ket{\psi(\theta)}$ if we would like to be as sensitive as possible to variations in $\theta$.~In our case, the state $\ket{\psi(\theta)}$ is fixed by the ATI dynamics, with some tunability afforded by the heralding protocol. Generally, however, this does not imply that the resulting state is globally optimal, as one could in principle optimize the QFI over the entire Hilbert space to find the probe state that maximizes the sensitivity of the parameter, but in our case we are restricted to the ATI dynamics.

Regarding the Classical Fisher Information, for a normalized probability distribution $P(\boldsymbol{p}|\theta)$ this is formally defined as 
\begin{equation}\label{Eq:CFI:def}
	\text{CFI}(\theta)
		= \int \dd \boldsymbol{p} \dfrac{[\partial_{\theta} P(\boldsymbol{p}|\theta)]^2}{P(\boldsymbol{p}|\theta)}.
\end{equation}
As before, we may work with the unnormalized version of the probability distribution $\Tilde{P}(\boldsymbol{p}|\theta)$, such that $P(\boldsymbol{p}|\theta) = \Tilde{P}(\boldsymbol{p}|\theta)/N(\boldsymbol{\theta})$ with $N(\boldsymbol{\theta}) = \int \dd \boldsymbol{p} \Tilde{P}(\boldsymbol{p}|\theta)$.~Given that
\begin{equation}
	\delta_{\theta} P(\boldsymbol{p}|\theta)
		= \dfrac{\partial_{\theta}\tilde{P}(\boldsymbol{p}|\theta)}{N(\theta)}
			- \dfrac{P(\boldsymbol{p}|\theta)}{N(\theta)} \partial_{\theta} N(\theta),
\end{equation}
we get for its squared value
\begin{equation}
	\big[\partial_{\theta} P(\boldsymbol{p}|\theta)\big]^2
		= \dfrac{
			\big[\partial_{\theta}
				\tilde{P}(\boldsymbol{p}|\theta)
			\big]^2}{N(\theta)^2}
			+ \dfrac{P(\boldsymbol{p}|\theta)^2}{N(\theta)^2} 
				\big[
					\partial_{\theta} N(\theta)
				\big]^2
			-\dfrac{2}{N(\theta)^2}
				\big[
					\partial_{\theta} N(\theta)
				\big]
				\big[\partial_{\theta}
					\tilde{P}(\boldsymbol{p}|\theta)
				\big],
\end{equation}
which introduced in Eq.~\eqref{Eq:CFI:def} results in
\begin{equation}\label{Eq:CFI:unnorm}
	\text{CFI}(\theta)
		= \dfrac{1}{N(\theta)}
			\int \dd \boldsymbol{p}
			\dfrac{
				\big[\partial_{\theta}
				\tilde{P}(\boldsymbol{p}|\theta)
				\big]^2}{\tilde{P}(\boldsymbol{p}|\theta)}
			-\dfrac{
				\big[
					\partial_{\theta} N(\theta)
				\big]^2
				}{N(\theta)^2}.
\end{equation}

\subsubsection{Evalutation of the QFI and CFI for the strong-field ionized state}
In the main text, we analyze how sensitive the PMD is to changes in the polarization mode onto which squeezing is applied, and compare this sensitivity to the fundamental limit available in the ATI state.~Rather than on specific heralded ATI states, this analysis ultimately relies on the the joint light-matter state after strong-field ionization, and how PMDs are extracted from it.~Right after the strong-field interaction, the dominant terms in the joint light-matter state are given by~\cite{rivera-dean_erasing_2026}
\begin{equation}\label{Eq:SM:Full:LM:state}
	\ket{\Psi(t)}
	= e^{i I_p(t-t_0)} \ket{\Psi(t_0)}
		+ \underbrace{\int \dd \boldsymbol{p} \int \dd^2 \alpha\ c(\alpha) 		\ket{\boldsymbol{p}}\otimes \ket{\Phi(\boldsymbol{p},t)}}_{\ket{\Tilde{\Psi}_{\text{ATI}}(t)}},
\end{equation}
where the first term, corresponding to the electron remaining in the ground state, does not depend on the polarization mode to which squeezing is applied, at least within the strong-field approximation~\cite{lewenstein_theory_1994,lewenstein_rings_1995}.~From this state, the photoelectron probability distribution is obtained as follows
\begin{equation}
	P(\boldsymbol{p})
		= \tr\big\{\!\dyad{\Psi(t)} \hat{\rho}(t)\big\}
		= \abs{\langle\boldsymbol{p}\vert\Tilde{\Psi}_{\text{ATI}}(t)\rangle }^2.
\end{equation}
and under the long pulse limit considered here, noting that the Gram matrix of the state fo realistic coupling parameters converges to the identity~[Fig.~\ref{Fig:SM:Gram:matrix}~(c)], we arrive at
\begin{equation}
	\tilde{P}(\boldsymbol{p}|\theta)
	= \sum_{n=n_{\text{critic}}} \!
	\Big[
	\abs{C_n(\alpha_n,\boldsymbol{p};\theta)}^2
	+ 
	\abs{C_n(-\alpha_n,\boldsymbol{p};\theta)}^2
	\Big].
\end{equation}

In what follows, we normalize the ATI probability distribution as 
\begin{equation}
	P(\boldsymbol{p}|\theta) = \dfrac{\Tilde{P}(\boldsymbol{p}|\theta)}{N(\theta)},
\end{equation}
where $N(\theta) = \int \dd \boldsymbol{p}\ \tilde{P}(\boldsymbol{p}|\theta)$, and therefore compare the CFI obtained from this probability distribution as in Eq.~\eqref{Eq:CFI:unnorm} with the QFI obtained from $\ket{\Psi_{\text{ATI}}(t)} = \relaxket{\Tilde{\Psi}_{\text{ATI}}(t)}/\sqrt{N(\theta)}$, as the first term in Eq.~\eqref{Eq:SM:Full:LM:state} is $\theta$-independent.~Consequently, in either way, evaluating the QFI or the CFI reduces to computations where the following derivative is involved
\begin{equation}
	\ket{\partial_{\theta}\Phi(\boldsymbol{p})}
	= \sum_{n=n_{\text{critic}}}^{\infty}
		\Big\{
			\big[
				\partial_{\theta} C_n(\boldsymbol{p};\alpha_n)
			\big]
			\ket{\alpha_n}
			+ 
			\big[
				\partial_{\theta} C_n(\boldsymbol{p};-\alpha_n)
			\big]
			\ket{-\alpha_n}
		\Big\}.
\end{equation}
In turn, for the derivative of $C_n(\boldsymbol{p};\alpha_n)$ we have the following
\begin{align}
	&\partial_{\theta}
	C_n(\boldsymbol{p};\alpha_n)
	=\dfrac{\Tilde{c}(\alpha_n;r)}{\abs{2\kappa^2 \alpha_n/\omega^2}}
			\partial_{\theta}B_n(\boldsymbol{p})
		\label{Eq:deriv:Cn}
	\\&
	\begin{aligned}\label{Eq:deriv:Bn}
		\partial_{\theta}B_n(\boldsymbol{p})
		= \int^{T}_{0} \dd \tau 
			\Bigg\{
			&
				i \dot{\phi}(\tau)
				\boldsymbol{E}_{\text{cl}}(\tau;\alpha)
					\cdot 
				\boldsymbol{d}
				\big(
					\boldsymbol{p}+\boldsymbol{A}_{\text{cl}}(\tau;\alpha)
				\big)
				+
				\dot{\boldsymbol{E}}_{\text{cl}}(\tau;\alpha)
					\cdot 
				\boldsymbol{d}
				\big(
					\boldsymbol{p}+\boldsymbol{A}_{\text{cl}}(\tau;\alpha)
				\big)
			\\&+ 
				\boldsymbol{E}_{\text{cl}}(\tau;\alpha)
					\cdot 
				\dot{\boldsymbol{d}}
				\big(
					\boldsymbol{p}+\boldsymbol{A}_{\text{cl}}(\tau;\alpha)
				\big)
			\Bigg\}
			e^{in\omega \tau+i\phi(\tau)},
	\end{aligned}
\end{align}
where the dot represents partial derivatives with respect to $\theta$.~Let us evaluate each of the terms in this expression:
\begin{itemize}
	\item \textbf{Vector potential.}~For the derivative of the vector potential with respect to the polarization we get
	\begin{equation}
		\dot{\boldsymbol{A}}_{\text{cl}}(t;\alpha)
		=A(\alpha)
			\big[
			\boldsymbol{\epsilon}_{\parallel}\cos(\theta)\sin(\omega t)
			- \boldsymbol{\epsilon}_{\perp}\sin(\theta)\cos(\omega t)
			\big].
	\end{equation}
	
	\item \textbf{Electric field.}~Following the definition of the vector potential, the electric field takes the form
	\begin{equation}
		\boldsymbol{E}_{\text{cl}}(\tau;\alpha)
		= -E(\alpha)
			\big[
				\boldsymbol{\epsilon}_{\parallel}
				\sin(\theta)\cos(\omega t)
				- \boldsymbol{\epsilon}_{\perp}
				\cos(\theta)\sin(\omega t)
			\big],
	\end{equation}
	and consequently we find for its derivative
	\begin{equation}
		\dot{\boldsymbol{E}}_{\text{cl}}(\tau;\alpha)
		= -E(\alpha)
			\big[
				\boldsymbol{\epsilon}_{\parallel}
				\cos(\theta)\cos(\omega t)
				+ \boldsymbol{\epsilon}_{\perp}
				\sin(\theta)\sin(\omega t)
			\big].
	\end{equation}
	
	\item \textbf{Dipole matrix element.}~Here, we use the following expression of the dipole matrix element that follows from modelling the atomic potential as Gaussian~\cite{lewenstein_theory_1994}
	\begin{equation}
		\boldsymbol{d}
			\big(
				\boldsymbol{p}
				+ \boldsymbol{A}_{\text{cl}}(t;\alpha)
			\big)
		= C \dfrac{\boldsymbol{p}+\boldsymbol{A}_{\text{cl}}(t;\alpha)}{\beta}
		\exp[-\dfrac{\big(\boldsymbol{p}+\boldsymbol{A}_{\text{cl}}(t;\alpha)\big)^2}{2\beta}],
	\end{equation}
	where $\beta = 0.8 I_p$ and $C$ is some complex-valued constant.~For its derivative we get
	\begin{equation}
		\begin{aligned}
			\dot{\boldsymbol{d}}
			\big(
			\boldsymbol{p}
			+ \boldsymbol{A}_{\text{cl}}(t;\alpha)
			\big)
			&=
			\dfrac{C}{\beta}
			\dot{\boldsymbol{A}}_{\text{cl}}(t;\alpha)
			\exp[-\dfrac{\big(\boldsymbol{p}+\boldsymbol{A}_{\text{cl}}(t;\alpha)\big)^2}{2\beta}]
			\\&\quad
			-
			C \dfrac{\boldsymbol{p}+\boldsymbol{A}_{\text{cl}}(t;\alpha)}{\beta^2}~
				\Big[
					\big(
						p_{\parallel} + A_{\text{cl},\parallel}(t;\alpha)
					\big)
					\dot{A}_{\text{cl},\parallel}(t;\alpha)
				+
					\big(
						p_{\perp} + A_{\text{cl},\perp}(t;\alpha)
					\big)
					\dot{A}_{\text{cl},\perp}(t;\alpha)
				\Big]
			\\& \quad\quad \times
			\exp[-\dfrac{\big(\boldsymbol{p}+\boldsymbol{A}_{\text{cl}}(t;\alpha)\big)^2}{2\beta}].
		\end{aligned}
	\end{equation}
	
	\item \textbf{Phase term.}~By phase term, we refer to the quantity in Eq.~\eqref{Eq:phase:term}, whose derivative reads 
	\begin{equation}
		\dot{\phi}(t)
		= \dfrac{A(\alpha)}{\omega}
		\big[\!
		-p_{\perp}\sin(\theta)\sin(\omega t)
		- p_{\parallel}\cos(\theta)\cos(\omega t)
		\big]
		- \dfrac{A(\alpha)^2}{2\omega}
		\sin(2\omega t)\sin(\theta)\cos(\theta)
	\end{equation}
\end{itemize}

\subsection{On the role of the light-matter coupling}\label{Subsec:SM:kappa}
The evaluation of quantum optical quantities in the context of strong-field quantum optics driven by bright squeezed light is challenging in its own right, as the number of photons involved can become exceedingly large.~For observables in which the driving field is traced out, such as PMDs or HHG spectra, it is often useful to invoke the classical limit associated with the quantization volume $V\to\infty$, and hence $\kappa \to 0$.~In this limit, the coherent states overlaps become sharply localized, effectively suppressing the off-diagonal contributions in the coherent state representation of the density matrix~\cite{gorlach_high-harmonic_2023}.~To illustrate this, consider a state of the form
\begin{equation}
	\ket{\Psi}
		= \int \dd \alpha \ \ket{\chi(\alpha)} \otimes \ket{\alpha},
\end{equation}
where $\ket{\chi(\alpha)}$ represents, in general, the state of the electron or the generated harmonic field.~For an observable $\hat{O}$ acting on the $\ket{\chi(\alpha)}$ subsystem, the expectation value is 
\begin{equation}
	\langle \hat{O}\rangle
		= \int \dd \alpha \int \dd \beta\
				\langle \chi(\beta)\vert\hat{O}\vert\chi(\alpha)\rangle \braket{\beta}{\alpha}.
\end{equation}
The coherent state overlap is given by $\abs{\braket{\beta}{\alpha}} =\text{exp}[- \abs{\beta-\alpha}^2/2]$ and, using $E_\alpha = 2 \kappa \alpha$, this can be written as $\abs{\braket{\beta}{\alpha}} \propto \text{exp}[-\abs{E_\beta-E_\alpha}^2/(8\kappa^2)]$.~Thus, in the limit of small $\kappa$, the overlap becomes sharply peaked around $E_\alpha = E_\beta$. Provided that $\langle \chi(\beta)\vert\hat{O}\vert\chi(\alpha)\rangle$ varies slowly over the width of this peak, the double integral can be approximated by its diagonal contribution, for instance through a stationary-phase approximation~\cite{olga_simpleman}
\begin{equation}
	\langle \hat{O}\rangle
		\simeq 
			\int \dd \alpha\ 
				\langle \chi(\alpha)\vert\hat{O}\vert\chi(\alpha)\rangle,
\end{equation}
which becomes increasingly accurate as $\kappa$ decreases.

An alternative approach is to retain the quantum optical degrees of freedom of the driving field explicitly, thereby preserving the coherence between different field components.~In practice, numerical calculations following this approach often employ larger values of $\kappa$, typically of the order of $10^{-3}$ a.u.~\cite{wang_high-order_2025,mao_benchmarking_2025,rivera-dean_erasing_2026}, to make the calculations computationally tractable.~Remarkably, such calculations can nevertheless reproduce the expressions obtained in the classical limit. However, when observables acting explicitly on the driving field are considered, the use of artificially large values of $\kappa$ can modify the overlap between the coherent state components and consequently underestimate features associated with the non-classicality of the optical state~\cite{rivera-dean_erasing_2026}.~This is where the analytical approach employed in this work becomes particularly advantageous in the context of ATI:~since the generated state is obtained analytically, its quantum optical properties can be evaluated for arbitrary values of $\kappa$, whenever the corresponding Gram matrix~[Fig.~\ref{Fig:SM:Gram:matrix}] is accounted for carefully.

\begin{figure}[h!]
	\centering
	\includegraphics[width=1\textwidth]{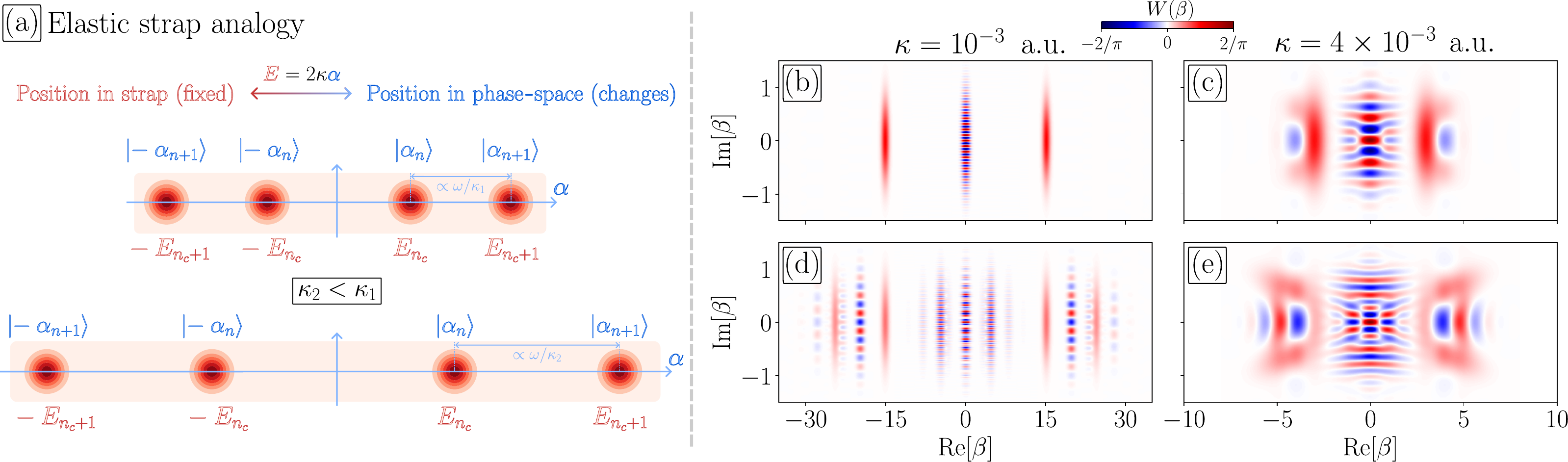}
	\caption{(a) Analogy between the effect varying $\kappa$ on phase-space and the stretching of an elastic strap. (b)-(e) Wigner functions of the states obtained for different values of $\kappa$, with $r$ varied such that the mean driving field intensity $I= \kappa^2 \sinh[2](r)$ remains fixed. Panels (b) and (c) correspond to $I= 4.73 \times 10^{11}$ W/cm$^2$, while panels (d) and (e) to $I = 1.28 \times 10^{12}$ W/cm$^2$.}
	\label{Fig:SM:Analogy:and:Wigners}
\end{figure}

The effect of varying $\kappa$ on the quantum optical properties of the ATI-heralded states can be visualized through an elastic strap analogy~[Fig.~\ref{Fig:SM:Analogy:and:Wigners}~(a)], similar to the analogy commonly used to illustrate the expansion of the universe in cosmology.~The coherent states appearing in the superpositions of Eq.~\eqref{Eq:SM:final:state} are associated with fixed electric field strengths $E_n$, determined by the semiclassical ATI rings~\cite{lewenstein_rings_1995} (see Eq.~\eqref{Eq:SM:Dirac:deltas}).~These field strengths can therefore be viewed as fixed positions on an elastic strap, with the corresponding coherent state amplitudes related to the electric fields strengths via $E_n = 2 \kappa \alpha_n$.~Consequently, changing $\kappa$ does not change the physical electric field strength associated with a given coherent state component, but the other way around, and therefore the separation between the corresponding coherent states in phase-space. In particular, decreasing $\kappa$ increases the separation between consecutive coherent states, which can be visualized as stretching the elastic strap: the positions associated with the different field strengths remain fixed relative to the strap, while their distances in phase-space increase.

This increased separation has direct consequences for the quantum optical properties of the state, which can be visualized through phase-space representations such as the Wigner function.~Figures~\ref{Fig:SM:Analogy:and:Wigners}~(b)-(e) show the Wigner functions of the quantum optical states corresponding to the ATI-heralded states at $\boldsymbol p=\boldsymbol 0$.~The two columns correspond to $\kappa=10^{-3}$ a.u. and $\kappa=4\times10^{-3}$ a.u., respectively and, within each row, the mean intensity of the driving field is kept fixed while the squeezing parameter is varied.~The first row corresponds to $I=4.73\times10^{11}$ W/cm$^2$, while the second corresponds to $I=1.28\times10^{12}$ W/cm$^2$, the latter involving larger values of $r$ and consequently a larger number of contributing ATI channels [Fig.~\ref{Fig:SM:Cn}].~Although the mean intensity and the underlying ATI structure are the same within each row, the corresponding Wigner functions exhibit substantially different interference patterns for the two values of $\kappa$.~Decreasing $\kappa$ increases the separation between the coherent state components in phase-space and consequently produces finer interference fringes in the Wigner function.~The characteristic fringe spacing scales approximately as $1/|\alpha|$, and therefore becomes progressively smaller as the coherent state amplitudes increase. For the parameters relevant to the main text, reaching $\kappa=10^{-8}$ a.u.~($\abs{\alpha_n}\sim10^6$) would require a phase-space resolution of order $10^{-6}$ along the quadrature axes, making a direct numerical evaluation of the Wigner function computationally prohibitive.

\begin{figure}
	\centering
	\includegraphics[width=0.9\textwidth]{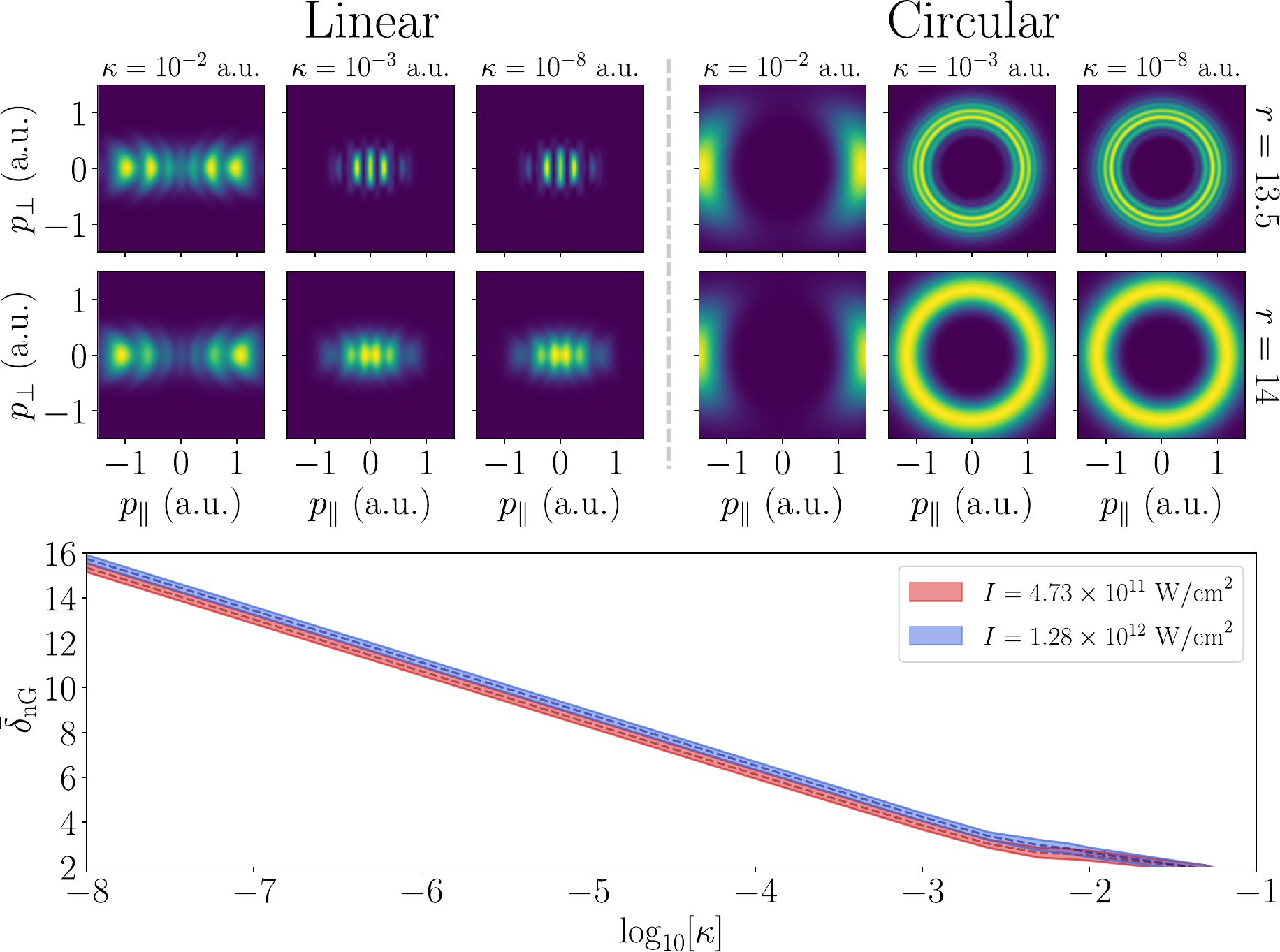}
	\caption{Upper panels display the changes in the PMD when keeping the intensity fixed and changing $\kappa$ and $r$ accordingly for the linear (left panel) and circularly (right panel) polarized cases.~The lower panel displays the mean (dashed line) and variance (shaded region) of the non-Gaussian distance taken with respect to $\boldsymbol{p}$ for squeezing along a linearly polarized mode.}
	\label{Fig:PMD:and:GD:kappa}
\end{figure}

The elastic-strap picture therefore provides an intuitive interpretation of the role of $\kappa$:~decreasing $\kappa$ leaves the physical electric field amplitudes unchanged while stretching their representation in quantum phase space.~In the classical limit, this stretching makes distinct coherent state components effectively orthogonal and justifies the diagonal approximation for matter observables.~At the same time, however, it generates increasingly fine phase-space structure in the quantum optical state, which cannot in general be captured reliably using coarse numerical discretizations.~This distinction is illustrated in Fig.~\ref{Fig:PMD:and:GD:kappa}, where the upper panels display the corresponding PMDs for squeezing applied to linear and circularly polarized modes, while the lower panel shows the non-Gaussian distance along the distribution as a function of $\kappa$ for the linearly polarized case.~As before, in all cases we fix the intensity $I = \kappa^2 \sinh[2](r)$ and vary $\kappa$ and $r$ accordingly to keep $I$ constant.

\begin{figure}
    \centering
    \includegraphics[width=0.8\textwidth]{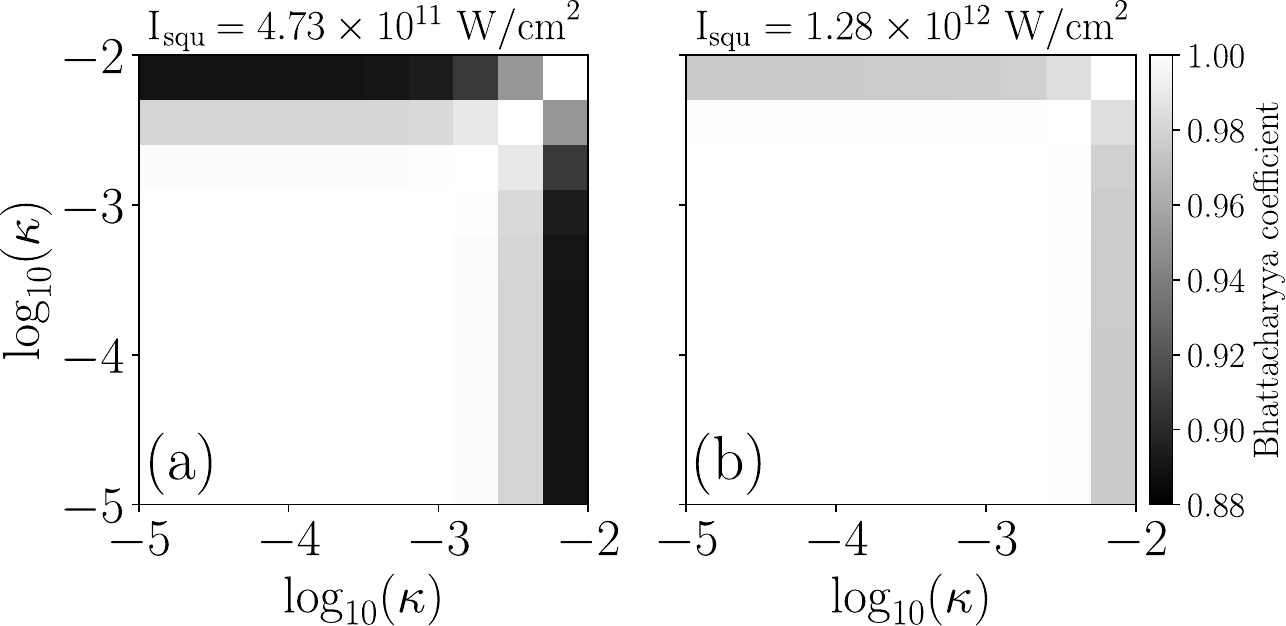}
    \caption{Bhattacharyya coefficient between the PMDs computed at fixed squeezing intensity $I_{\text{squ}} = \kappa^2 \sinh[2](r)$ for different values of $\kappa$.~Here, squeezing has been applied to a linearly polarized mode, although the same behavior is found for other polarization modes.}
    \label{Fig:SM:BC}
\end{figure}

For the PMDs, we observe that, except for very large values of $\kappa$, the distribution remain largely unaffected. Indeed, consistently with Refs.~\cite{wang_high-order_2025,mao_benchmarking_2025}, values as large as $\kappa = 10^{-3}$ a.u.~are already sufficient to reproduce strong-field observables obtained in the classical-limit approach.~This is further emphasized in Fig.~\ref{Fig:SM:BC}, which displays the Bhattacharyya coefficient that quantifies the overlap between two probability distributions defined over the same set of outcomes. In our case, we define it as
\begin{equation}
    \text{BC}(\kappa,\kappa')
        = \int \dd \boldsymbol{p} \sqrt{P(\boldsymbol{p|\kappa})P(\boldsymbol{p|\kappa'})},
\end{equation}
where $P(\boldsymbol{p|\kappa})$ corresponds to the PMD obtained for a fixed squeezing intensity when varying $\kappa$ accordingly.~In contrast, and as already illustrated by the Wigner functions in Fig.~\ref{Fig:SM:Analogy:and:Wigners}, the increasing separation between coherent state components has substantial consequences for the quantum optical properties of the state.~This is evidenced in the lower panel, showing the mean non-Gaussian distance as a function of $\kappa$, averaged over all momenta $\boldsymbol{p}$.~The non-Gaussian distance increases rapidly as $\kappa$ decreases and becomes larger for increasing squeezing parameters $r$, as greater squeezing involves more coherent states in the superposition.~Thus, the resulting increase in the number of components, together with their increasing separation in phase-space as $\kappa$ decreases, enhances the non-Gaussian character of the quantum optical state.

\begin{figure}
	\centering
	\includegraphics[width=0.8\textwidth]{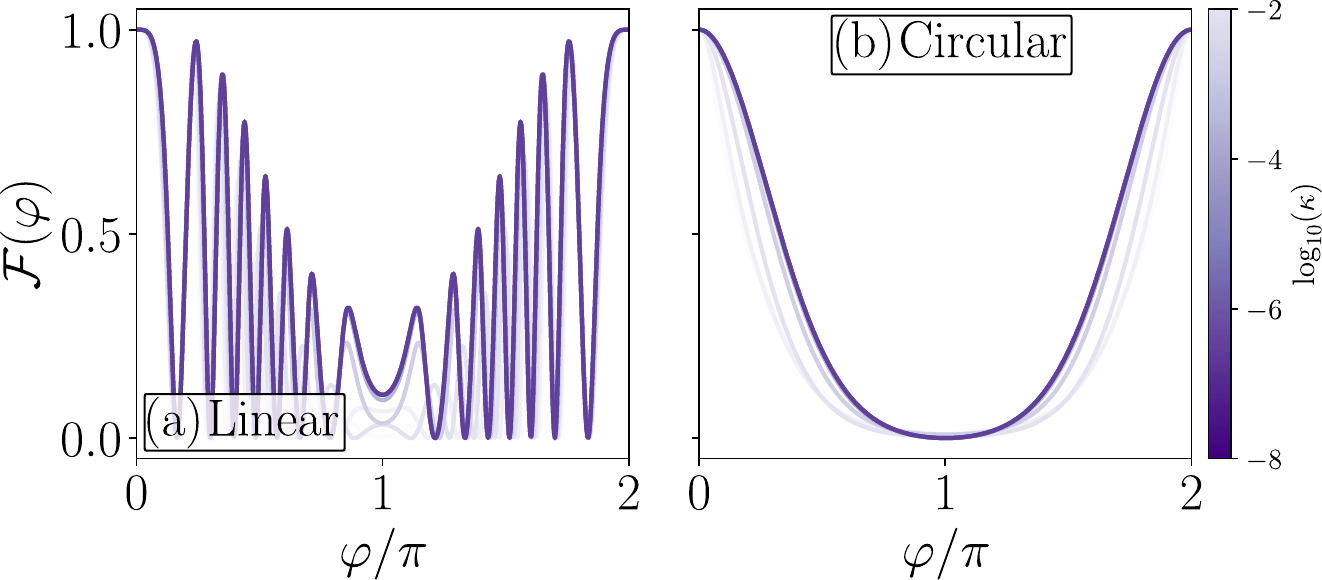}
	\caption{Fidelity of the ATI-heralded state at fixed photoelectron energy as a function of the propagation angle $\varphi$, for squeezing applied to (a) a linearly polarized mode, with $\abs{\boldsymbol{p}}=0.5$ a.u., and (b) a circularly polarized mode, with $\abs{\boldsymbol{p}}$ chosen as in Fig.~\ref{Fig:SM:Prob:Fid:radius}(a). In all cases, the mean driving-field intensity is fixed to $I=1.28\times10^{12}$ W/cm$^2$.}
	\label{Fig:SM:Fid:g}
\end{figure}

Finally, Fig.~\ref{Fig:SM:Fid:g} shows the dependence of the fidelity along an ATI ring on $\kappa$, analogous to the analysis presented in Fig.~\ref{Fig:GD:&:Fid} of the main text.~Although the fidelity exhibits the same qualitative dependence on the angle $\varphi$ for all values of $\kappa$, its precise value varies slightly as $\kappa$ is decreased.~The results converge to those obtained for $\kappa=10^{-8}$ a.u. already at $\kappa\simeq10^{-4}$ a.u.

\subsection{Estimate in the number of measurements required in ideal homodyne detection}\label{Sec:SM:Homodyne}
One of the standard approaches for the tomographic reconstruction of quantum optical states is homodyne detection~\cite{smithey_measurement_1993}. In homodyne detection, one measures the probability distribution associated with a given field quadrature,
\begin{equation}
	P(x_\varphi) = \abs{\braket{x_\varphi}{\psi}}^2,
\end{equation}
where $\ket{\psi}$ is an arbitrary quantum optical state and $\ket{x_{\varphi}}$ are the eigenstates of the quadrature operator $\hat{X}_{\varphi} =  (\hat{a}e^{-i\varphi}+\hat{a}^\dagger e^{i\varphi})/\sqrt{2}$.~Since the coherent state amplitudes composing our ATI-heralded state lie along the $x_{0}$ axis, one of the most relevant signatures of its non-Gaussian character is the interference structure  appearing around the origin of phase-space in its Wigner function ~[Fig.~\ref{Fig:SM:Analogy:and:Wigners}~(b)-(d)], probed by the conjugate quadrature $\varphi = \pi/2$.~Using Eq.~\eqref{Eq:SM:rel:B:pos:neg}, the corresponding quadrature probability distribution can be written as
\begin{equation}
	P\big(x_{\pi/2}\vert \boldsymbol{p}\big)
		=  \abs{\braket{x_\varphi}{\Phi(\boldsymbol{p})}}^2
		\propto \abs{
						\sum_{n=n_c}
							\abs{C(\alpha_n)}e^{-x_{\pi/2}^2/2}
								\Big[
									\text{cos}(\alpha_n x_{\pi/2} \sqrt{2}) (1+e^{i n\pi})
									+ i \text{sin}(\alpha_n x_{\pi/2} \sqrt{2}) (1-e^{i n\pi})
								\Big]
						}^2,
\end{equation}
Thus, the quadrature probability distribution consists of a sequence of oscillations modulated by a Gaussian envelope, with characteristic angular frequency depending on the specific ATI channels that are opened, in general given by $\omega_{x_{\pi/2}} = \alpha_n \sqrt{2}\propto (\omega/\kappa)\sqrt{2}$.

In this subsection, we would like to characterize how many homodyne measurement shots are required to resolve these interference fringes.~To estimate this number, we discretize the quadrature probability distribution into bins; if $M$ bins are used to resolve one oscillation of the measured probability distribution, the bin width is
\begin{equation}
	w = \dfrac{\pi}{M \alpha \sqrt{2}}.
\end{equation}
Here, the factor of two relative to the period of the underlying oscillatory amplitude arises because the measured probability distribution is proportional to its squared modulus, which doubles the oscillation frequency and therefore halves the observable fringe period.~Let $N_{\text{bin}}$ denote the total number of homodyne shots required to obtain the desired statistical precision for a given bin.~Given that the probability for an individual measurement to fall within a bin centered at $x_{\pi/2}$ is $wP(x_{\pi/2}\vert\boldsymbol{p})$, then the number of events $n$ detected in this bin after $N_{\text{bin}}$ shots follows the binomial distribution
\begin{equation}
	P(n)
		= \mqty(N_{\text{bin}} \\ n)
				\big(
					wP(\boldsymbol{p})
				\big)^{n}	
				\big(
					1-w P(\boldsymbol{p})
				\big)^{N_{\text{bin}}-n},
\end{equation}
with mean $\mu_{\text{bin}} = N_{\text{bin}} w P(\boldsymbol{p})$ and variance $\sigma^2_{\text{bin}} = N_{\text{bin}}w P(\boldsymbol{p})(1-wP(\boldsymbol{p}))$.~For a sufficiently large number of bins, $wP(\boldsymbol{p}) \ll 1$, the relative statistical error becomes
\begin{equation}
	\epsilon \simeq \dfrac{1}{\sqrt{N_{\text{bin}}wP(\boldsymbol{p})}}.
\end{equation}
Consequently, obtaining a relative statistical error $\epsilon$ in a given bin requires
\begin{equation}
	N_{\text{bin}}
		= \dfrac{1}{\epsilon^2 w P(\boldsymbol{p})}
		= \dfrac{M\alpha \sqrt{2}}{\pi \epsilon^2 P(\boldsymbol{p})}
		\sim \dfrac{1}{\epsilon^2}\mathcal{O}\bigg(\dfrac{\omega}{\kappa}\bigg).
\end{equation}

On the other hand, the Gaussian envelope of the quadrature distribution has variance $\sigma_{x_{\pi/2}}^2 = 1$, and therefore the number of observable probability fringes within a characteristic width $\sigma_{x_{\pi/2}}$ of the envelope is
\begin{equation}
	N_{\text{peaks}}
		= \dfrac{\sigma_{x_{\pi/2}}\alpha\sqrt{2}}{2\pi}
		\sim \mathcal{O}\bigg(\dfrac{\omega}{\kappa}\bigg).
\end{equation}
Assuming a comparable statistical precision is required for each resolved bin, the total number of homodyne shots scales as $N_{\text{total}} = N_{\text{peaks}}\times N_{\text{bins}} \sim \mathcal{O}([\omega/(\epsilon\kappa)]^2)$.~For typical ATI parameters in atomic systems ($\kappa = 10^{-8}$ a.u.), and a relative error of $10\%$, this corresponds to approximately $10^{14}-10^{15}$ measurements.~Importantly, this estimate accounts only for the number of measurements required to resolve the quadrature structure of a successfully heralded ATI state.~The total experimental cost would be further increased by the number of measurements required to obtain successful heralding events and, for complete homodyne tomography, by the number of quadrature angles $\varphi$.~These additional factors, however, are independent of $\kappa$ and therefore do not modify the quadratic scaling shown earlier in this paragraph.
%TC:endignore
\end{document}